\documentclass[preprint,12pt]{elsarticle}

\usepackage{graphicx}

\usepackage{amssymb}
\usepackage{amsmath}
\usepackage{textcomp}

\usepackage{todonotes}

\journal{Journal of Colloid and Interface Science}

\begin{document}

\begin{frontmatter}



\title{Effect of elasticity on the drying pattern of confined colloidal droplets}


\author[label1]{Ilaria Beechey-Newman}
\author[label1]{Andreas Andersen Hennig}
\author[label1]{Yann Dumay}
\author[label1]{Ren\'e Tammen}
\author[label1,label2]{Erika Eiser}

\affiliation[label1]{organization={Porelab, Dept. Physics, Norwegian University of Science and Technology},
            addressline={H\o{}gskoleringen 5}, 
            city={Trondheim},
            postcode={NO-7491}, 
            state={Tr\o{}ndelag},
            country={Norway}}

\affiliation[label2]{organization={Department of Physics, University of Cambridge},
            addressline={J. J. Thomson Avenue}, 
            city={Cambridge},
            postcode={CB3 0HE}, 
            state={Cambridgeshire},
            country={United Kingdom}}
\begin{abstract}
Sessile droplets containing suspended solid particles often display drying patterns resembling a coffee-ring, with most colloids deposited at the contact line\,\cite{deegan1997capillary}. However, when the evaporation of a particle-laden droplet is strongly throttled due to being confined in a flat quasi-sealed  cylindrical cell, the resulting drying patterns show an outer monolayer followed by an abrupt transition to a labyrinth-like fingering pattern\,\cite{beechey2025confined}. Here we show how the fingering pattern changes when we introduce Laponite\textregistered \,clay to the continuous aqueous phase of the droplet, which induces gelation of the aqueous phase of the colloidal sample during the drying process. On varying the Laponite\textregistered \,concentration, the samples show vastly different drying behaviours ranging from cracking and fracturing as a result of induced elasticity, to fingering instabilities resembling patterns formed by aqueous colloid suspensions without any added clay, though the presence of small quantities of Laponite does alter the fingering morphology. We propose that the disc-shaped nano-clays stick to the colloidal surface, acting like a surfactant, which accounts for the morphological differences in the fingering regimes. 
\end{abstract}


\end{frontmatter}



\section*{Introduction}

Recently, Beechey-Newman \textit{et al.}\,discovered that particle-laden droplets form intricate drying patterns when confined in a flat, cylindrical cell that allows only for very slow drying\,\cite{beechey2025confined}. These patterns display monolayers of particles in the outer region of the cylindrical cell, while in the inner region the colloids organise into an interconnected labyrinthine structure of fingers, with length scales and orientations that change abruptly as a function of radial position\,\cite{beechey2025confined,hennig2026arc}. 
To our knowledge, such patterns were neither observed in drying sessile droplets, nor in droplets confined between two parallel plates, when drying is much faster due to exposure to atmospheric conditions at their free liquid-water circumference (see review article by Thampi\,\cite{thampi2023drying}). 

\begin{figure}[t!]
\centering
\includegraphics[width=1\textwidth,keepaspectratio]{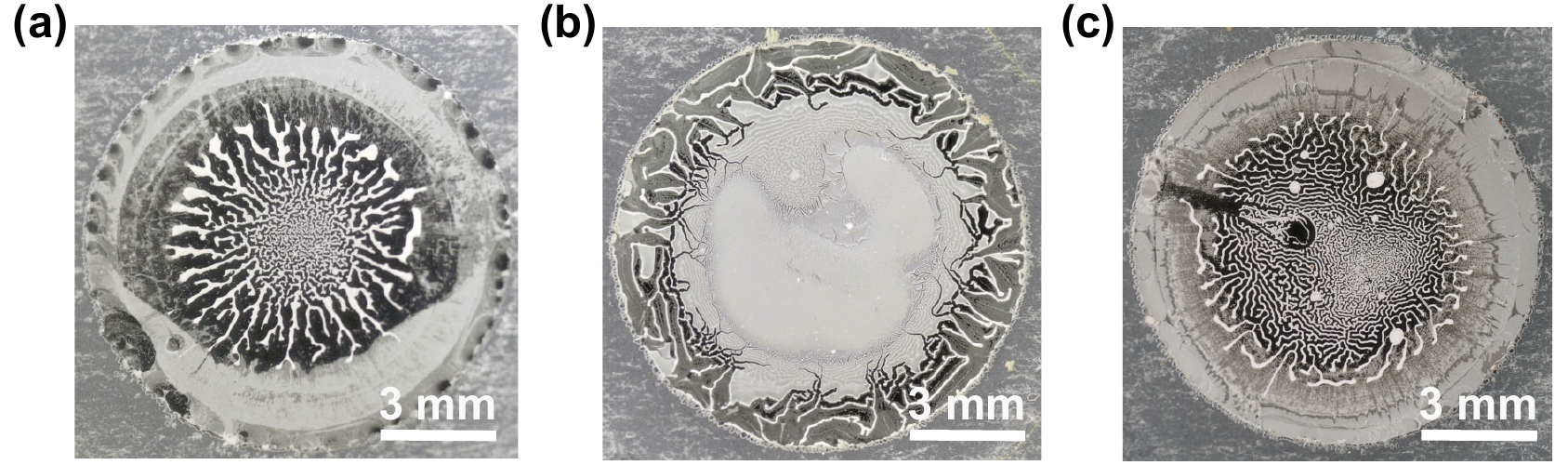}
\caption{Photographs of typical drying patterns taken with a macro-zoom. (a) The pattern formed by a 1\,wt\% TPM solution prepared in pure deionized water;  (b) the drying pattern of a 1\,wt\% TPM in deionized water, containing 0.6\,wt\% Laponite; (c) and 0.2\,wt\% Laponite. All samples were prepared in shallow sample cells with a diameter of 12\,mm and height $\sim$\,80\,$\mu$m, as illustrated in Fig.\,\ref{fig2}.}\label{fig1}
\end{figure}

Here we report how the labyrinthian pattern-formation of negatively charged TPM (3-(trimethoxysilyl)propyl methacrylate) particles suspended in deionized water (Fig.\,\ref{fig1}\,(a)) is affected when small quantities of Laponite\textregistered\, clay are added to the suspension (Fig.\,\ref{fig1}\,(b) and (c)). The choice to use Laponite\textregistered, referred to in the following as Laponite, is due to its ability to induce gelation in aqueous solutions. It is a synthetic nano-clay consiting of disk-shaped particles of 1\,nm thickness and average diameter of $\sim$\,25\,nm (Fig.\,\ref{fig2}\,(a)) which, in aqueous suspensions, carry a positive charge on their edges and a negative charge on their flat faces, as illustrated in Fig.\,\ref{fig2}\,(a)\,\cite{ruzicka2011fresh}. This charging state is what causes their aqueous solutions to age with time, transforming gradually from an initially Newtonian liquid to a non-ergodic solid gel or glass\,\cite{ruzicka2011fresh,jabbari2004ageing,xu2018liquid}. The extent and rate of the transition from a liquid to a non-ergodic solid state depends sensitively on the Laponite concentration and overall ionic strength of the suspension. 
Concentrations of 3.0\,wt\% render deionised water gelled within a day, while 0.5\,wt\% suspensions can take months to do so\,\cite{ruzicka2011observation,xu2018liquid}. However, the onset of gelation and the associated increase in the viscoelasticity of the suspension can occur considerably sooner. In any case, given that the formation of labyrinthine patterns of confined droplets of aqueous TPM suspensions takes roughly one week\,\cite{beechey2025confined}, the addition of low concentrations of Laponite allows for the introduction of slow and, in principle, incomplete gelation over the timescale of the drying experiments, while still enabling the preparation of samples with initially liquid suspensions.

In the following, we show, using video and confocal microscopy, that the presence of the nano-clay has a dramatic effect on the drying patterns of the confined colloidal solutions.
We propose that the ageing process of Laponite in water forces a phase separation between a clay containing gel phase and a more fluid colloid phase, with both eventually forming a highly complex pattern of cracks and/or labyrinthine structures (Fig.\,\ref{fig1}\,(b),(c)). We hypothesise that the Laponite disks act as a solid surfactant for the negatively charged TPM colloids, adsorbing to the colloid surface via their positively charged rims in an upright orientation. This gives the colloids an appearance resembling that of a stegosaurus dinosaur, hence we name our colloids \textit{stegloids}. We show that the ratio of the number density of colloids to Laponite disks plays a crucial role in the final drying patterns observed.

\section*{Results}
\subsection*{Pattern formation process and kinetics}
\begin{figure}[t!]
\centering
\includegraphics[width=1\textwidth,keepaspectratio]{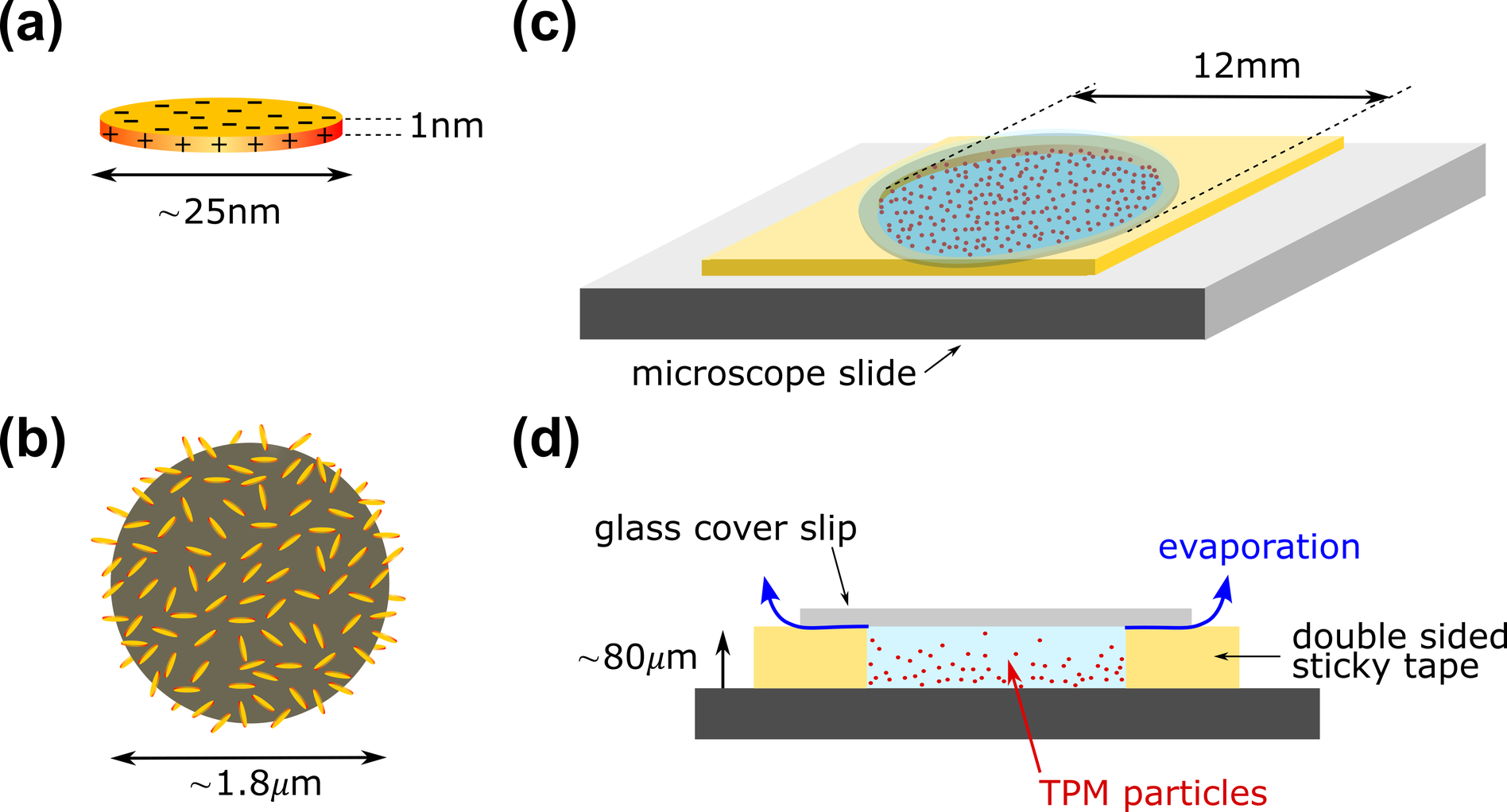}
\caption{Schematic of (a) an individual Laponite clay disk and its surface charge distribution, (b) a negatively charged TPM particle coated with Laponite disks, (c) the sample drying chamber, filled with an aqueous TPM-Laponite solution, confined between a microscope slide and a cover slip, held apart by a sticky tape and (d) a cross-sectional side view of the same drying chamber.}\label{fig2}
\end{figure}

All samples were prepared by confining a 25-30\,$\mu$l large droplet of either a pure TPM or TPM-Laponite suspension between a microscope slide and a coverslip, which were separated by a double-sided sticky tape of $\sim$\,80\,$\mu$m height, as shown in Fig.\,\ref{fig2}. The double-sided sticky tape restricts the evaporation rate to the contact line between the coverslip and the tape itself, thus quasi-sealing the sample cell such that the humidity within the cell was maintained to nearly saturation. Beechey-Newman \textit{et al.}\,reported that pure TPM suspensions formed fully dried patterns in 8\,\textpm\,4\,days, when left at room temperature\,\cite{beechey2025confined}. They also reported that when the sealing tape was damaged, such that the samples dried in less than 2 days, no labyrinthine structures developed.  However, TPM-Laponite mixtures typically reached their final solid-deposit structures within 6\,\textpm\,4\,days.  

For comparison, we prepared all samples with a 1\,wt\% concentration of $\sim 1.8$\,$\mu$m large TPM particles (unless stated otherwise), while the Laponite concentration was varied from zero to 1.0\,wt\%. Because of the negative zeta potential of the TPM particles (roughly -36\,mV) we hypothesise that some of the Laponite disks adsorb onto the colloid surface via their positively charged edges, acting like a solid surfactant. However, the negatively charged flat surfaces of the platelets should prevent them from packing parallel to each other or sitting flat on the negatively charged colloid surface. Therefore, they can form a single layer, possibly of upright standing particles with random orientation to each other, resembling a house-of-cards structure, and hence we call the resulting prickly TPM particles \textit{stegloids}. The stegloids, as a result of these clay disks on the TPM surface, are therefore likely to alter the effective particle interactions as compared to uncoated TPM colloids.

We observe clear differences in the drying behaviour of pure TPM (Fig.\,\ref{fig1}\,(a)) and stegloid suspensions (Fig.\,\ref{fig1}\,(b),(c)). The amount of added clay particles leads to distinctly different patterns formed: Laponite concentrations larger than 0.2\,wt\% lead to cracking patterns around the outer edges (Fig.\,\ref{fig1}\,(b)), suggesting that the unbound clay renders the continuous phase viscoelastic, while samples with $\sim$\,0.2\,wt\% added Laponite (Fig.\,\ref{fig1}\,(c)) shows drying behaviour that is very similar to the evaporation of pure TPM droplets. The only difference is that $\leq$\,0.2\,wt\% Laponite with 1\,wt\% TPM samples display a finer structure, with uniquely different fingering morphology.  

\begin{figure}[t!]
\centering
\includegraphics[width=.85\textwidth,keepaspectratio]{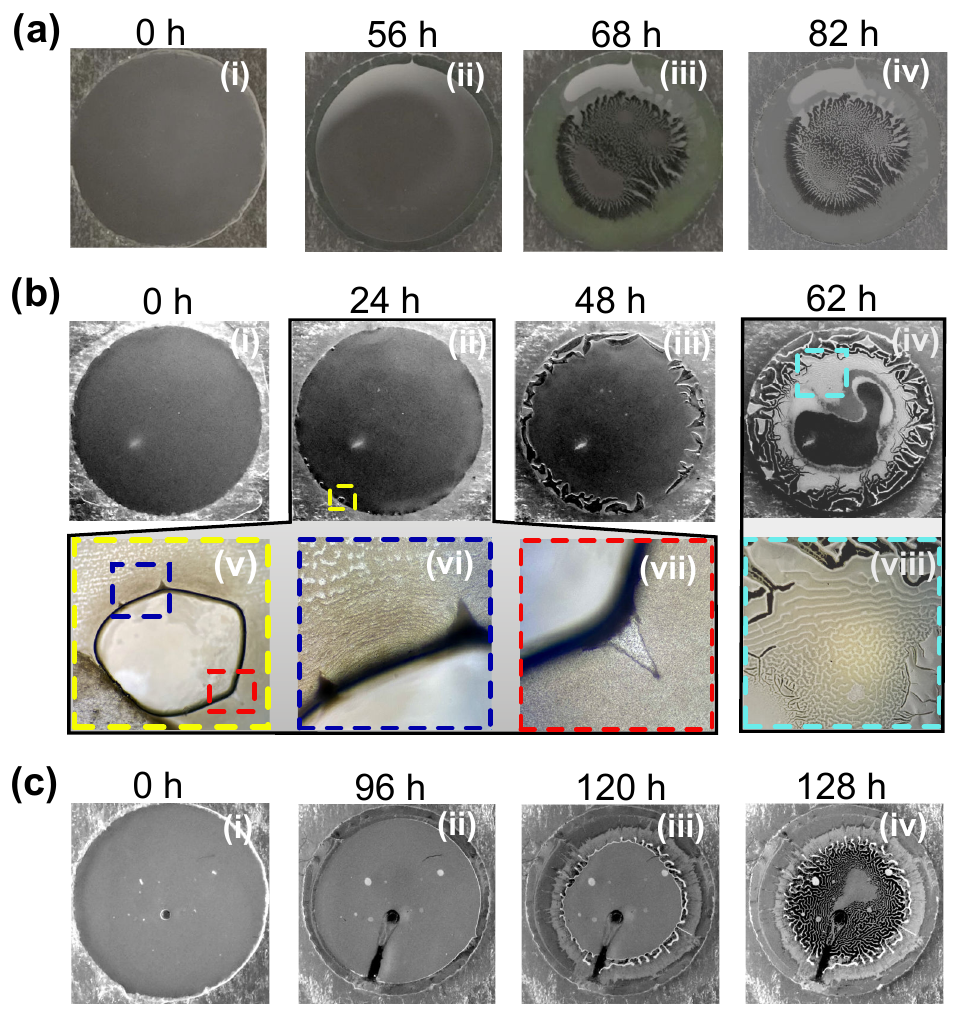}
\caption{(a) Time-lapse photographs of a drying 1\,wt\% TPM solution: (i) shows the initially fully filled sample cell; (ii) after 56\,h air-bubbles have formed and coalesced leaving a detached capillary bridge; (iii) this is followed by a colloidal monolayer deposition and then a sudden jump to a fast fingering-formation after 68\,h; (iv) photograph of the fully dried sample. (b) Photographs of the 1\,wt\% TPM and 0.6\,wt\% Laponite sample taken from video V2: (i) shows the initially fully filled sample; (ii) image showing the emergence of distorted air bubbles, which are magnified in microscopy images (v-vii); (iii) image showing how these cracks grow; (iv) the sample continues drying developing more fine tree-structured patterns as shown in the microscope image (viii). (c) Photographs of a drying 1\,wt\% TPM sample with 0.2\,wt\% Laponite taken from video V3: (i) initial sample with a trapped air bubble near the centre; (ii) after air-bubbles have formed and coalesced (iii) after a short period of monolayer deposition and onset of finger formation and (iv) after almost fully formed pattern (see Fig.\,\ref{fig1}\,(c))).}\label{fig3}
\end{figure}

The drying process of pure TPM suspensions in strong confinement was described in detail by Beechey-Newman \textit{et al.}\,\cite{beechey2025confined} and is captured in Fig.\,\ref{fig3}\,(a) and Video\,V1. It can be summarised as follows: (1) Within the first 2 days we observe the formation and growth of air bubbles at the edge of the initially fully filled sample chamber (Fig.\,\ref{fig3}\,(a)i)). These air bubbles coalesce, leading to the formation of a capillary bridge between the top and bottom surfaces (Fig.\,\ref{fig3}\,(a)ii)). (2) The air-water interface of the capillary bridge then continues to recede radially, depositing a monolayer of colloidal material on both confining surfaces as it does so (Fig.\,\ref{fig3}\,(a)iii) \cite{denkov1992mechanism,deegan1997capillary}). (3) As the speed with which the interface of the bridge increases more colloids build up at the air-water interface, thus forming a colloidal crust between the confining surfaces. When the mechanical stresses in the crust overcome the surface tension of the capillary bridge it buckles to form more interface, thus facilitating further evaporation. The resulting fingers show distinct transitions from being initially wide and oriented towards the centre at larger radii to being slightly more tangential and thinner at more intermediate radii. Near the centre the fingers become even thinner with random orientations\,\cite{hennig2026arc}. Importantly, the fingers remain liquid and connected between the top and bottom surface throughout their formation, which also explains why they form almost identical colloidal labyrinthine patterns on both surfaces. This instability region typically evolves within a day or less (see Fig.\,\ref{fig3}\,(a)iii) and iv), and video V1).

The addition of 0.6\,wt\,\% Laponite to a 1\,wt\% TPM suspension accelerates the pattern formation process and produces a distinctly different deposit morphology (Fig.\,\ref{fig1}\,(b)). At the outer perimeter, the structures formed are reminiscent of cracking patterns due to the emergent viscoelasticity in the sample\,\cite{jabbari2004ageing}. This is followed by maze-like tree structures in an intermediate annular region, and a disordered central part. In Fig.\,\ref{fig3}\,(b) we show snapshots of the different drying stages while time-lapse video V2 shows the full drying experiment. 

Like in the pure TPM samples, air bubbles form at the cell edge within the first 24\,h. However, the bubbles in the samples with 0.6\,wt\% Laponite appear significantly distorted (Fig.\,\ref{fig3}\,(b)ii), showing flattened edges with sharpened corners developing pointed cracks (Fig.\,\ref{fig3}\,(b)v-vii). The darkening of the regions around the bubbles and cracks indicates a local accumulation of stegloids and Laponite. The shape and behaviour of the growing bubbles suggest that the surrounding suspension has already developed significant viscoelasticity within less than a day and is being compressed by the expanding bubbles (Fig.\,\ref{fig3}\,(b)vi).

This rapid gelation contrasts with pure Laponite in deionized water without evaporation. Previous measurements showed that 0.4 and 0.8\,wt\% Laponite solutions begin to gel only after about 12 and 8 weeks  respectively\,\cite{xu2019phd,ruzicka2011observation}, while 1.6\,wt\% solutions start forming a gel within 24 hours of preparation. We argue that this accelerated ageing is caused by water evaporation through the newly created air–water interface, which not only increases the bulk concentration of Laponite but also generates a rapid water flux that transports both the stegloids and the much lighter unbound clay disks towards the interface. The accumulation of clay at the interface rapidly increases the local Laponite concentration, promoting gelation in the outer region of the sample, while the suspension further inwards initially remains fluid, presumably due to the lower concentration of unbound Laponite. 

The air-filled bubbles continue to grow in the shape of viscoelastic fractures predominantly along the tangential direction (Fig.\,\ref{fig3}\,(b)iii). Moreover, neighbouring cracks do not coalesce as they grow closer to each other. Instead, they grow around or past each other with increasingly irregular shapes, while the viscoelastic ridges between them continue to shrink due to evaporation. The contraction of these ridges forces the stegloids trapped within them closer together, as evidenced by the progressive darkening of the ridges in the high-resolution Video V4 and zoomed-in Video V5 taken for another 1\,wt\% TPM sample containing 0.6\,wt\% Laponite. 

At intermediate radii, ranging from 4 to 3.5\,mm, the large cracks cease to grow further and instead much finer, finger-like structures develop (Fig.\,\ref{fig3}\,(b)(viii)). These fingers are distinctly different from those observed in pure TPM suspensions, showing more tangential than radial orientation. They are also less well defined in that the surfaces between them appear to be occupied by stegloid deposits and Laponite gel.

Finally, after a very short time where the fine fingers started to become more randomly oriented, fingering ceases altogether and the central region becomes opaque, with no discernible structure, which suggests a flat deposition of the remaining aggregated stegloids, as is seen in the fully dried sample shown in Fig.\,\ref{fig1}\,(b).

The 1\,wt\% TPM sample with 0.2\,wt\% Laponite shows a drying pattern that is similar to the ones seen in pure TPM samples (Fig.\,\ref{fig1}\,(a) and Fig.\,\ref{fig3}\,(a)). Both remain fluid throughout the drying process and show a radial fingering pattern when fully dried. Again, the early stages of the drying process are shown in Fig.\,\ref{fig3}\,(c) for direct comparison with the high Laponite concentration regime behaviour. The full drying experiment is shown in time-lapse video V3.

Within a few hours first air bubbles appear and coalesce to form a detached capillary bridge after 4 days (Fig.\,\ref{fig3}\,(c(i)-(ii))). No cracks due to viscoelasticity in the sample are observed. The air initially trapped in a bubble at the centre of the sample partially escapes to the outer rim, but the bubble does not appear to influence the subsequent pattern formation process. Indeed, after an initial monolayer deposition of stegloids on the top and bottom surfaces, fingers start to form after roughly 110 hours (Fig.\,\ref{fig3}\,(c)(iii)), which is very similar to the average samples of pure TPM. After 5 days and 8 hours the pattern has almost completely formed (Fig.\,\ref{fig3}\,(c)(iv)). The final pattern as seen in Fig\,\ref{fig1}\,(c) is formed 2 hours later. This is not necessarily the point at which the entire sample is fully dried. As in pure TPM samples, the fingers remain connected between the top and bottom surfaces but rupture as evaporation continues over the next $\sim$24 hours, without affecting the final pattern morphology. In supporting Fig.\,S1 we show microscope images of a finger tip that has separated into deposits at the top and bottom surfaces of the sample cell. 

To understand the differences in drying behaviour of 1\,wt\% TPM suspensions with 0.6\,wt\% and 0.2\,wt\% added Laponite, we initially considered whether, at the lower Laponite concentration, the majority of the nano-clay disks are consumed in coating the TPM colloids, leaving very little free Laponite in suspension to undergo gelation.
To investigate this possibility, we estimated the number of Laponite disks required to form a monolayer of upright standing disks on the surfaces of all TPM colloids, assuming that the disks can freely rotate about their long axis. We refer to this as the `coating limit'. Using four packing scenarios of the discs on the colloids, namely hexagonally close packed (HCP), random close packed (RCP), random loose packed (RLP) and random sequential adsorption (RSA), we find the highest amount of clay disc per 1.8\,$\mu$m (1.3\,$\mu$m) TPM particle to be 18861 (6832) for HCP and 1143 (4109) for RSA, respectively (see Supporting Information S1.1 and Table ST1)\,\cite{feder1980random,torquato2000random,kubala2022random}. However, even for the highest packing density considered, the formation of such a monolayer only marginally reduces the concentration of free Laponite in a sample containing 0.2\,wt\% added Laponite, irrespective of the TPM particle size used (Supporting Tables ST2 and ST3). Hence, numerous layers of Laponite would need to adsorb onto the TPM colloids for the depletion of free Laponite through adsorption to account for the experimentally observed crossover in drying behaviour, which we consider unlikely.

In any case, experiments performed with varying Laponite concentrations between 0.05\,wt\% and 1\,wt\% indicate a clear crossover at approximately 0.2\,wt\% added Laponite, irrespective of the TPM particle size used (Fig.\,S2). Instead of this crossover being governed by the coating limit, we propose that, at these lower Laponite concentrations, the local accumulation of free Laponite during drying is insufficient to induce significant gelation of the continuous phase prior to finger formation. Hence, the pattern formation process remains dominated by the assembly of the TPM colloids rather than by the gelation of the continuous phase. At higher Laponite concentrations, however, gelation of the continuous phase appears to dominate the pattern formation process. For comparison, we also performed drying experiments with pure Laponite suspensions (Fig.\,S3) and observed similar ridge formation processes and structures at larger radii to those observed in the TPM-Laponite samples. This further supports our hypothesis that the formation of these ridges is governed by the ageing and gelation of Laponite rather than by the assembly of the TPM colloids.  

\subsection*{Structure of fully dried patterns}

\begin{figure}[t!]
\centering
\includegraphics[width=\textwidth,keepaspectratio]{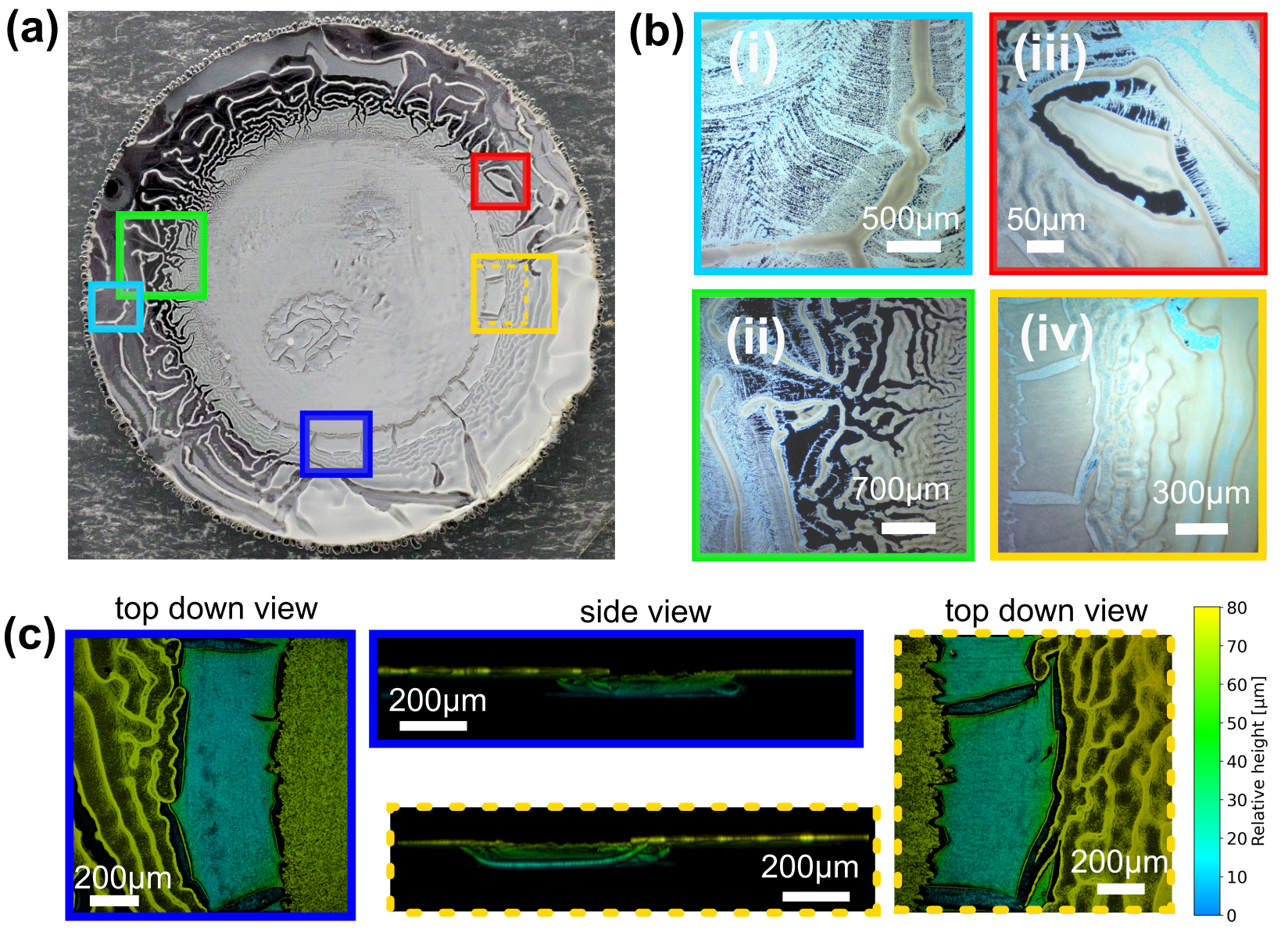}
\caption{(a) Photograph of a fully dried sample of a 1\,wt\% TPM (fluorescently labelled, 1.3\,$\mu$m large particles) with 0.6\,wt\% Laponite. (b) Darkfield microscopy images of various regions in the sample as indicated by the cyan, green, red and yellow boxes in (a). (c) Confocal microscopy images of the blue and yellow dashed boxed regions taken in top-down view. The corresponding $z$-scans show the side view of the entire projected fluorescent intensity when looking from the left at the images in the top-down views. The majority of the colloidal material is on the top surface (yellow at $\sim$110\,$\mu$m) with sections that appear to have detached from the top
and remain stuck to the bottom surface (cyan at $\sim$40\,$\mu$m).}\label{fig5}
\end{figure}

To better understand the structures formed during the drying of TPM-Laponite suspensions, we examined the dried deposits using darkfield and confocal microscopy. We first consider a 1\,wt\% TPM sample containing 0.6\,wt\% Laponite, prepared using fluorescently labelled TPM particles of 1.3\,$\mu$m diameter (Fig.\,\ref{fig5}\,(a)). The darkfield microscopy image (i) in Fig.\,\ref{fig5}\,(b) shows a close-up of the outer region ($\sim$2\,mm wide), where the initial bubbles have developed into air-filled fractures bordered by feather-like deposits and wider opaque ridges. In these samples, the rapidly formed fractures appear to force the stegloids predominantly onto the top surface through shear. The opaque ridges between these feather-like monolayers are composed of Laponite gel that has shrunk due to evaporation and is densely coated with stegloids (see confocal images in Supporting Fig.\,S4\,(b)). These ridges are $\sim$20\,$\mu$m wide and are found on both the coverslip and the bottom surface (see Video V5).

A striking feature of the dried samples is the bright blue colour observed in parts of the stegloid monolayers on the glass surfaces (Fig.\,\ref{fig5}\,(b)). In darkfield microscopy, densely packed monolayers of TPM particles act like a diffraction grating for white-light illumination, giving rise to structural colours that depend on the spacing and arrangement of the colloids\,\cite{beechey2025confined}. However, the presence of Laponite coatings on the colloids may alter both their packing arrangement and the refractive index in the gaps between them. Laponite clay has a refractive index of 1.54\,\cite{neumann1971rheological}, which is close to that of the TPM particles (1.512). Hence, the refractive index difference between the TPM colloids and the Laponite coating between them will be smaller than for pure TPM particles in air. These differences in the organisation and optical properties of the monolayers may account for the preferential scattering of blue light.

Thinner dendritic Laponite ridges decorated by stegloids can also be found between the bigger opaque ridges that border the large fjord-like cracks. The volume of the entrapped soft Laponite gel between the `fjords' continues drying by shrinking and thereby expelling most of the stegloids onto the top and bottom surface of the cell in form of monolayers that are formed by curved strings of aggregated stegloids (Fig.\,\ref{fig5}\,(ii)-(iv). We hypothesise that the stegloids may form into chains due due the Laponite coating providing a certain 'stickiness' to the particle surface, perhaps due to local 'micro' gelation between stegloids when they approach closely. These curved strings appear to reflect the flow of the stegloids during gel contraction, and are particularly visible in confocal images, where they appear like sand dunes between the thin Laponite ridges, which all end in rounded tips (see photographs in the Supporting Fig.\,S4 and S5, respectively).  These stegloid monolayers also appear bluish in darkfield microscopy. 

Confocal microscopy images in Fig.\,\ref{fig5}(c), Supporting Fig.\,S4 and S5 (showing an opened-up sample) support our observation that ridges and stegloid monolayers form both on the top and bottom surfaces of the cell as they are initially connected. Focusing on the blue and yellow-dashed box in Fig.\,\ref{fig5}(a) we see cracked flakes at a radius of around 3\,mm from the centre. The total projected fluorescent intensities emitted by the stegloids in these regions was collected in top-down ($xy$-planes, summing across the $z$-stack) and side ($zx$-plane, summing $xy$-intensities) views. A larger fraction of the stegloids and dried Laponite gel is found on the top surface, both in the outer region characterised by large fjord-like cracks and in the disordered central region. Between these two regions is a ring of dried flakes of stegloid monolayers that appear to have detached from the top surface and remain attached to the lower one. This becomes apparent from the Supporting Fig.\,S6, where we show a sample in which one of the flakes has come off and dislodged. A 3D scan obtained using optical microscopy, presented in Supporting Fig.\,S7, shows the colloid distribution across the entire sample and, in particular, within the dislodged flake. 

\begin{figure}[t!]
\centering
\includegraphics[width=\textwidth,keepaspectratio]{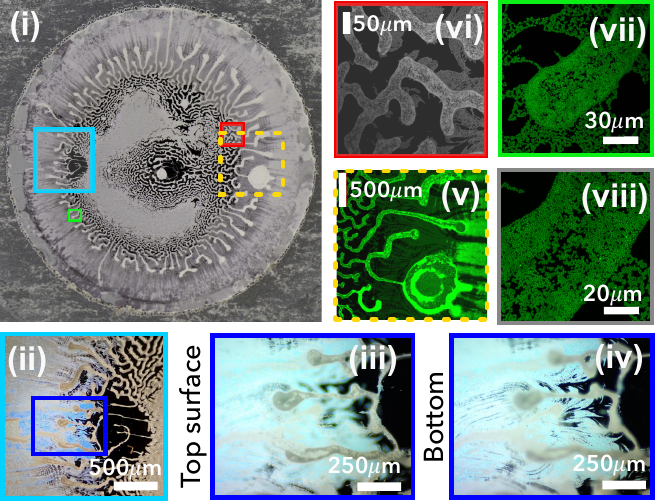}
\caption{(i) Photograph of a 1\,wt\% TPM sample with 0.2\,wt\% Laponite taken with a macro-zoom objective. Here we used fluorescently labelled, 1.3\,$\mu$m large TPM particles. (ii) Darkfield-microscopy images zooming into the sample (cerulean box) using a white LED-light source and further magnification ((iii) and (iv); blue box), focusing on the top and bottom surfaces. (v)-(viii) Confocal-microscopy images zooming in on two different finger ends (green box), at a region showing fingers embedded in patterned  stegloid monolayers formed by stick-slip motion (yellow dashed box) and further fingers at the midrange (red box).}\label{fig4}
\end{figure}

Turning now to samples with low concentrations of added Laponite ($\leq$\,0.2\,wt\%), we have seen that both the finger formation process and the final dried patterns are broadly similar to those of pure TPM suspensions (Fig.\,\ref{fig4}). However, the onset of buckling, the finger thickness and frequency are distinctly different\,\cite{hennig2026arc,hennig2026colloid}.In the Laponite sample the transition from a pure monolayer deposition to the appearance of fingers starts at slightly larger radii ($\sim$\,4\,mm from the centre) and with a higher frequency, which results in thinner fingers. Moreover, a partial monolayer deposition continues, though in a stick-jump or stick-slip motion of the contact line of the receding capillary bridge, while the fingers keep growing\,\cite{wilson2023evaporation,bhardwaj2009pattern,chattopadhyay2022malleable}. The stegloid deposition between the fingers ends only at radii of about 3\,mm, which coincides with a transition to thinner fingers with more tangential orientation. The stick-slip motion is particularly visible as `lace-type' structures in the darkfield and confocal-microscope images shown in Fig.\,\ref{fig4}\,(ii)-(v). 

When zooming further in on the fingers (Fig.\,\ref{fig4}\,(vii),(viii)), we see that the fluorescently labelled stegloids in the finger tips and bifurcations arrange in 2 or 3 stacked layers at the perimeters and are more sparse at the centres, while the fingers formed by pure TPM colloids pack in almost perfect monolayers\,\cite{beechey2025confined}. Nevertheless, both pure TPM particles and stegloids deposit on the bottom and top glass surfaces of the cell (Fig.\,\ref{fig4}\,(iii),(iv)). This suggests that, as in pure TPM samples, the fingers remain connected between the coverslip and the supporting microscope slide during pattern formation, before rupturing upon further evaporation.

Unlike in pure TPM samples, where the fingers ultimately consist of colloidal monolayers, in some regions of the samples containing 0.2\,wt\% Laponite we observe the formation of small cracks within individual fingers during the final stages of drying, after the overall labyrinthine pattern has formed (Supporting Fig.\,S1), suggesting some local gelation behaviour within the fingers, even if macroscopically we don't see evidence of gelation like we do for high concentration samples. We hypothesise that as evaporation continues, the concentration of free Laponite in the remaining liquid phase increases massively locally within the fingers, which would accelerate the ageing process and could account for the apparent localised gelation at the centres of the fingers (see also Table ST2 in the Supporting Information SI.1). 

As in the samples containing 0.6\,wt\% Laponite, parts of the stegloid monolayers on the glass surfaces in samples containing 0.2\,wt\% Laponite exhibit a characteristic blue colour in darkfield microscopy (Fig.\,\ref{fig4}\,(ii)-(iv)). The observation of this structural colour in the absence of extensive gelation of the continuous phase further supports our hypothesis that it arises from the presence of Laponite coatings on the TPM colloids. Finally, samples containing $\sim$\,0.2\,wt\% Laponite often show a more disordered aggregation of stegloids at the centre. These samples still contain some free clay particles in suspension, which may further promote the aggregation of the stegloids remaining at the centre through the formation of localised regions of Laponite gel between neighbouring stegloids. 

Given that a Laponite concentration of approximately 0.2\,wt\% marks the crossover between the two drying regimes, the pattern morphology appears to be particularly sensitive to small variations in sample composition around this concentration. Hence, slight variations in the TPM-to-Laponite ratio arising during sample preparation may account for the differences between the patterns shown in Fig.\,\ref{fig4}, Fig.\,\ref{fig1}\,(c) and Fig.\,\ref{fig7}. At concentrations further above or below this crossover, such small variations in composition appear to have less pronounced effects on the overall pattern morphology, and they still show a labyrinthian structure (Fig.\,S2).

\section*{TPM samples with little Laponite versus TPM samples with NaCl}

Returning to TPM samples with low concentrations of Laponite, we have seen that they remain liquid throughout the drying process and show patterns that are similar to those obtained from pure TPM suspensions. A comparison with TPM suspensions containing NaCl presented by Hennig \textit{et al.}\,\cite{hennig2026colloid} shows even greater similarities. We also note that the Zeta-potentials of the pure TPM particles and the clay-coated stegloids are very similar (-40\,mV and -38.5\,mV; see Supporting Fig.\,S8(a)).

\begin{figure}[t!]
\centering
\includegraphics[width=1\textwidth,keepaspectratio]{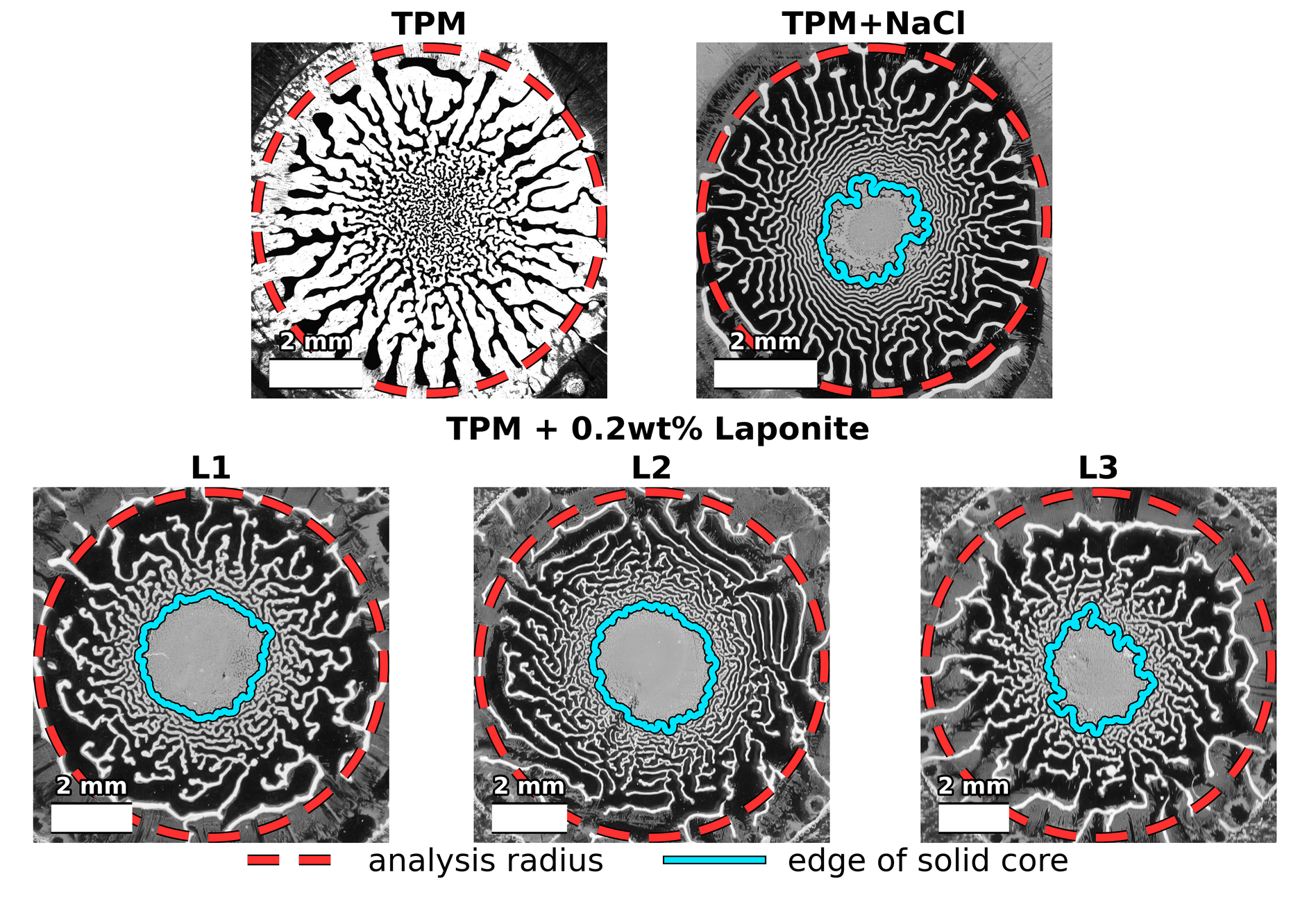}
\caption{Original images of the patterns we use for the image analysis; the outer monolayers have been cropped. All samples were prepared with a 1\,wt\%  solution of 1.8\,$\mu$m large TPM particles. From left to right: Pure TPM sample (Fig.\,\ref{fig1}\,(a)); TPM sample with 50\,mM NaCl; 3 TPM samples with 0.2\,wt\% Laponite (L1-L3). The area we analyse is within the red dashed line and the edge of the solid aggregated or gelled core region, delineated by the cerulean line. The latter is used to define an average of our aggregation radius $r_a$.}\label{fig6}
\end{figure}

In the following we quantify the dried patterns of 1\,wt\% TPM samples with 0.2\,wt\% Laponite (samples L1, L2 and L3), a pure TPM sample and one containing 50\,mM NaCl. Their photographs are shown in Fig.\,\ref{fig6}. We deliberately removed the monolayers and tips of the outer fingers and focus only on the regions between the red dashed and cerulean coloured lines, to analyse the distribution of fingers, their orientation and opening angles of their bifurcation. We start by first cleaning and binarizing the images, as described in Supporting Information S1.2 and Fig.\,S9.

The most obvious effect of Laponite in the drying droplet is the gelled centre, which we quantify with an average aggregation radius $r_a$. 
This is a property we also see in the salt sample, although with different characteristics of the central aggregates. Adding salt lowers the Debye screening length and energy barrier in the DLVO forces between the negatively charged TPM particles. Indeed, we have found that the salt concentration is slowly increasing as the inscribed liquid circle decreases, which is evidenced by the appearance of micron-sized salt crystals at the centre of the dried samples\,\cite{hennig2026colloid}. The Laponite samples often form a gel of densely packed stegloids instead.
The cerulean lines in Fig.\,\ref{fig6} represent the transition from discernible fingers to the random aggregation at the centre. Investigating all TPM-Laponite samples, we show that the average aggregation radius $r_a$ increases with increasing Laponite concentration; the method and resulting curve are presented in SI.2 and Fig.\,S13 and S14.

We notice that the fingers of the low-concentration Laponite samples generally show more perpendicular orientation to the drying direction, compared to pure TPM patterns. This becomes clear when we quantify the deflection angle of the fingers away from the radial direction, which we obtain by skeletonize the patterns and converting the fingers to vectors $\vec{v}$ of equal length $|\vec{v}|=0.05$\,mm\cite{hennig2026colloid}. 
For each vector position, we define a director $-\hat{r}$ pointing towards the centre of the pattern.
The deflection angle $\phi$ is defined as the angular difference between vectors $\vec{v}$ and $-\hat{r}$
$$\phi = \arccos\big(\big|\frac{\vec{v} \cdot (-\hat{r})}{|\vec{v}|} \big|\big).$$

\begin{figure}[t!]
\centering
\includegraphics[width=1\textwidth,keepaspectratio]{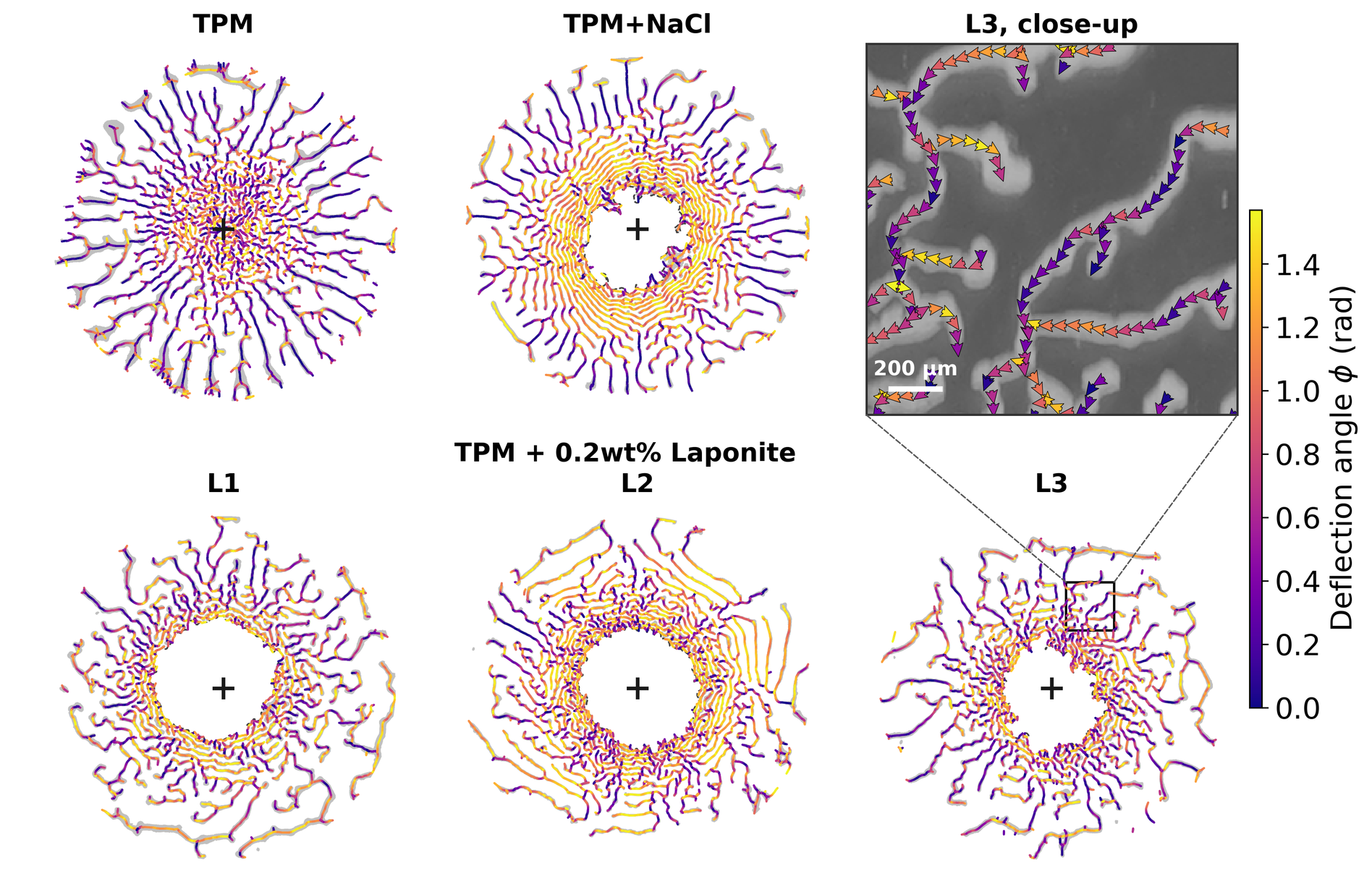}
\caption{Maps of the calculated deflection angle, \emph{i.e.} the deviation from perfectly directed fingers. A deflection angle of 0 means the finger points toward the centre (marked with a ``+") and an angle of $\pi/2$ indicates a tangential finger pointing perpendicular to the $\hat{r}$-direction.}\label{fig7}
\end{figure}

Typical computed deflection angles are displayed in Fig.\,\ref{fig7}. 
We find that the average deflection angles increase slightly towards the centre in Laponite samples, measuring 0.85, 0.93 and 0.77 radians for L1, L2 and L3 respectively.
For comparison, the mean deflection angle for pure TPM pattern is around 0.60.
This information can also be expressed as function of radius to see how this characteristic changes as the droplet dries.
The salted droplet was previously observed to transition from radial to transversal fingers in a band-like structure around the aggregated centre\,\cite{hennig2026colloid}; the deflection angle in the Laponite patterns do not change with radius, as shown in Fig.\,S11 in the SI.

We also note that for any roughly radial, disordered patterns, the choice of centre is not trivial. 
Yet, for this analysis, the choice of centre is important, as it defines the deflection angle with respect to the `true' centre.
Here we use the `entropy centre', which was shown to be optimal for the analysis of pure TPM-patterns \cite{hennig2026arc}. In Supporting Fig.\,S10 we show the computed information entropy maps of the samples in Fig.\,\ref{fig6}. 
When compared to their corresponding centre of mass, we find that the overall statistics does not change considerably between these two methods.

In pure viscous fingering the fingers advance down a pressure gradient.
In our samples the gradient points towards the centre, so we expect the fingers to grow mainly radially, below random orientations at $\phi=\pi/4$.
Although the pure TPM patterns are different from pure viscous fingers, they share the characteristic of directed fingers. 
The addition of Laponite adds local stresses within the droplet. 
These stresses do not need to point towards the centre and increase in strength as the stegloids are transported to the air-water interface of the capillary droplet as it evaporates.
As mentioned before, we argue that the weakly more attractive stegloids form a crust, which is harder to break due to evaporation than the repulsive TPM particles, leading to a more tangential orientation of the fingers.
We find that the merging of the branches, characterized by branch opening angles, do \emph{not} change drastically with Laponite. 
Therefore, the mechanism of merging and splitting fingers is similar, but the growth direction is no longer set solely by the radial pressure gradient.

\section*{Discussion and Conclusion}
Our experiments show that adding Laponite clay discs to slowly drying, strongly confined colloidal TPM suspensions can induce unexpectedly rapid gelation at the outer perimeter of the sample cell, which we attribute to the outward capillary flow of stegloids and free Laponite disks. The resulting radial gradient in the Laponite concentration, and hence presumably in the viscoelastic properties of the suspension, is thought to give rise to the different pattern morphologies observed as drying progresses inwards. However, it remains unclear precisely how these spatial variations in the suspension properties govern the transition from large fjord-like cracks to finer, predominantly tangential fingers, and the eventual cessation of fingering towards the centre of the sample. 

The growth of the initial air bubbles into large fjord-like cracks in 1\,wt\% TPM samples with Laponite concentrations larger than 0.2\,wt\% can be thought of as the invasion of a low-viscosity fluid (air) into a complex viscoelastic fluid. The angular and branching shapes of the initial invading air bubbles resemble small viscous fingers, with the growth mechanism then appearing to transition from viscous fingering to viscoelastic, and perhaps ultimately elastic, fracturing as drying progresses\,\cite{jin2024comparison,Lemaire1991viscoelastic}. As the Laponite suspension ages, its characteristic stress relaxation time increases. Initially, the suspension may be able to relax the stresses imposed by the growing air bubbles through viscous flow. However, as the stress relaxation time becomes comparable to or exceeds the characteristic timescale of bubble growth, the suspension responds increasingly elastically. This could account for the observed transition from viscous fingering to fracturing. Similar transitions from viscous fingering to viscoelastic fracturing have been observed during the radial displacement of ageing Laponite suspensions in Hele-Shaw cells as the ageing time of the suspension is increased\,\cite{parmar2022pattern}, as well as in other viscoelastic systems like magma\,\cite{Sanchez2023flowtofracture}. The elasticity of the cracks forming is particularly visible in the timelapse recordings in Video V4, where we see rounded cracking tips occasionally retracting momentarily to then proceed growing. We attribute this temporary retraction to the formation of other cracks elsewhere in the sample, thereby reducing local pressure differences. A similar behaviour has been observed in methane venting from lake sediments\,\cite{scandella2011conduit}.

Another interesting feature of the invading air fingers is their predominantly tangential growth. Typically, one might expect predominantly radial growth of viscous fingers due to the radial pressure gradient within the sample. However, we suggest that perhaps, given the predominantly radial nature of the evaporation-driven fluid flow, more Laponite would accumulate at the tips of radially growing fingers than along the sides. This means that the tips of a radially growing finger would be more viscous/gelled, and thus continued air invasion is more difficult in the radial direction through the tip than creating a new tangentially oriented tip where this effect is lessened. This could account for the predominantly tangential growth of the large fjord-like cracks.

Alternatively, TPM suspensions containing lower added Laponite concentrations remarkably produced labyrinthian drying patterns that are similar to those produced by pure TPM samples, and did not appear to undergo significant gelation during pattern formation. We argue that the clay disks act as solid surfactants arranging with their positively charged edges upright on the TPM surfaces. Though we find that the stegloid particles have only a very slightly less negative zeta potential than the uncoated TPM particles, analysis of their drying patterns shows remarkable similarities to those formed by TPM suspensions containing salt. The main difference was that the stegloids formed fingers that contained gelled Laponite at their centre while fingers in the salt samples were composed of dense colloidal monolayers. The mechanisms by which the interparticle interactions are modified in these two systems may be very different. While the addition of salt reduces the electrostatic repulsion between the colloids, we think that the presence of Laponite makes the colloids somewhat 'sticky', given their tendency to organise into chains of particles. This may be due to the presence of the Laponite coatings themselves or to localised gelation of free Laponite between neighbouring stegloids. This suggests that small changes in the colloid-colloid interactions can strongly influence the overall pattern formation in slowly drying particulate systems. 

We also note that when Laponite is present we often observe the growth of larger bubbles in the sample few hours after preparation, which leads to asymmetric patterns. We hypothesize that this is due to ageing of the TPM colloids, which gradually accumulate molecular CO$_2$ at their surface due to the presence of silanol groups\,\cite{vogel2022charging}. This molecular CO$_2$ will be displaced by the clay disks that bind with their rims to the colloid surface via DLVO forces. The dispersed gas molecules accumulate in these large bubbles through Ostwald ripening and eventually escape via the air bubbles forming at the outer border of the cell in the first few days of drying. 

We were also interested in how the presence of clay particles in general, irrespective of their gelation behaviour, affects the pattern formation process. Hence, we performed drying experiments with suspensions of another clay mineral, illite, which does not readily undergo gelation at the concentrations used (0.6\,wt\%). Pure illite suspensions also produced labyrinthine fingering patterns (Fig.\,S9), analogous to those produced by pure TPM suspensions, although the specific finger morphology was unique. This further supports our hypothesis that the suppression of labyrinthine fingering in samples containing higher concentrations of Laponite is a consequence of gelation dominating the pattern formation process. Moreover, unlike the spherical, micrometre-sized TPM colloids, illite particles are irregular platelets with lateral dimensions ranging from tens of nanometres to a few micrometres and typical thicknesses of 5-20\,nm. It would seem, therefore, that although the geometry of the suspended particles may influence the morphology of the fingers formed, the particles themselves do not need to have a particular geometry for fingers to form.

In this work therefore, we show that the addition of nano-clays to a colloidal suspension left to dry under strong confinement can significantly influence the pattern of the deposit left behind, either by modifying colloid-colloid interactions or inducing gelation of the continuous phase.

\section*{Materials and Methods}
\subsection*{Chemicals} 
All chemicals were used as received. TPM particles were synthesized using ammonium hydroxide solution (28\%), 3-(tri-methoxysilyl)-propyl methacrylate (TPM) oil (98\%), AIBN (98\%), 4M HCl, DMSO (ACS reagent >99\%), Chloroform (anhydrous, 99\%), and 3-aminopropyl trimeth-oxysilane (97\%), all from Sigma Aldrich.
BODIPY 505/515 from Thermo Fischer Scientific was used to fluorescently label the colloids. 
The solvent was deionised water purified in a Merck Millipore Milli-Q Direct-Q 3 UV system. 
Laponite\textregistered\, XLG was obtained from Rockwood Clay Additives. Purified illite was purchased from MuseChem, USA.

\subsection*{Colloid Synthesis}
We synthesised TPM particles of diameter $d_{p} \sim 1.8\,\mu m$, following a simple bench-top synthesis route detailed in the work by Beechey-Newman \textit{et al.}\,\cite{beechey2025confined} and van der Wel \textit{et al.}\,\cite{van2017preparation}. The resulting colloidal dispersion was washed by centrifugation, replacing the supernatant with fresh, deionized water 3 times. The density of these particles is reported to be 1.314\,g\,cm$^{-3}$, and their refractive index is 1.512\,\cite{van2017preparation}.

For confocal microscopy, the colloids were fluorescently labelled. This was done using an alternative synthesis that allowed the incorporation of a dye, in this case BODIPY 505/515, inside the particles\,\cite{liu2019colloidal}. This method produced particles with a slightly smaller diameter of $\sim 1.3$\,$\mu$m, but are otherwise chemically identical.
In either case, the final TPM suspension was kept for later use at $4\,^{\circ}$C.

\subsection*{Sample Preparation with Laponite}
Before making a TPM-Laponite sample, we prepared a stock solution of Laponite in water of the desired concentration, by weight percent, and left it to stir vigorously for 24\,hours. In the case that dilution was necessary to achieve lower concentrations of Laponite, a sample, of known mass and volume, of the stock solution was removed and water was added as appropriate, by mass. These diluted solutions were vortexed vigorously for a few minutes to ensure the Laponite disks were fully dispersed. As Laponite gelation begins as soon as agitation has ceased, the all solutions were used immediately after preparation. 

TPM-Laponite suspensions were then made by first centrifuging a few ml of pre-made 1\,wt\% TPM suspension at 6000\,rpm for 5\,minutes. The supernatant water was quickly removed and replaced with an equal volume of the desired, freshly prepared Laponite solution. The colloids were then gently vortexed so as to re-disperse them in the new Laponite solution. Again, given that the Laponite ageing process begins right after the stirring was stopped, we quasi-sealed the fresh TPM-Laponite solution in our cylindrical cells and left them for drying immediately. 

For samples made without any TPM colloids, i.e. with only Laponite, the stock solution was prepared in the same way as already described, but 2 - 3 drops of a 0.5\,g/ml aqueous solution of methylene blue was also added before mixing for 24\,hours. This was done so as to be able to visualise the Laponite in the drying sample, as Laponite on its own is colourless. As methylene blue is able to stick to the surface of the Laponite, this allows the Laponite pattern to be better visualised. 

Sample cells were made by first cleaning a fresh microscope slide with isopropanol and a KimTech\textregistered \,tissue, and then wiped dry with a second fresh one. Then, a piece of $\sim80\,\mu$m thick double-sticky tape with a 12\,mm diameter hole on it was placed on to the slide and the backing paper was removed. A 30\,$\mu$l drop of the TPM-Laponite suspension was placed in the middle of the cylindrical cell, which was then closed by gently lowering a round coverslip ($\varnothing = 15$\,mm)over the top of it.

\subsection*{Bright- and Darkfield Microscopy and Photography}
Bright-field and dark-field microscopy were performed using an Amac microscope, equipped with 5$\times$, 10$\times$ and 40$\times$ objectives, and a CMOS camera. Larger fields of view were photographed with an iPhone 13 through the eye-piece with 10$\times$ magnification. Timelapse movies were recorded with a FUJIFILM X100F digital camera with a Fujinon aspherical lens, Super EBC, $f=23$\,mm 1:2, from Japan. High resolution photographs of the full samples were obtained with a Lumix S5 II camera equipped with a SIGMA 70\,mm 1:2:8 DG Macro $\varnothing49$ macro zoom.
Three-dimensional images, reconstructed from tile scans in the $x-y$ plane and different $z$-positions throughout the sample, were obtained using a Zeiss Axioskop 2 plus microscope with a manual sample stage that was motorized and controlled using a home-build motorization and Python code. Images were taken with a Grashopper C3 CCD camera from FLIR. This allowed us to stitch together images taken with a 40 $\times$ objective, thus visualizing all individual colloids in the drying patterns.

\subsection*{Confocal Microscopy}
A Leica DMi8 SP8 confocal microscope was used to image the 3D structure and distribution of both the separated Laponite gel phase, as well as the colloids themselves in the dried TPM-Laponite suspensions. 
Fluorescently labelled TPM colloids with the hydrophobic dye BODIPY 505/515 were used as described before.
The Laponite gel phase was fluorescently labelled with a very small amount of the water soluble Rhodamine\,B dye that was added to the Laponite stock solution. In water, Rhodamine\,B has a broad excitation peak at around 546\,nm and its peak emission is in the range of 567-575\,nm.
We used the LAS X 3D visualization tool of the confocal microscope to generate 3D images.

\subsection*{Zeta-potential Measurements}
We used a Zetasizer Nano‑ZS from Malvern to measure the Zeta potential of pure TPM particles in deionized water (-40\,mV) and of two different ratios of TPM with Laponite concentrations (-38.5\,mV; see Supporting Fig.\S7(a)). 

\subsection*{Scanning Electron Microscopy}
SEM Images were taken using a Hitachi Model S-3400N instrument, equipped with a thermionic electron emission gun and an Everhart-Thornley secondary electron detector. A suspension of 1\,wt\% TPM particles coated with 0.2\,wt\% Laponite was prepared as above, diluted 10$\times$. Subsequently a drop of was placed on the sample stage and let to dry before measuring it in the SEM (see Supporting Fig.\,S7(b). 

\section*{Data availability}
Source data are available for this paper from the corresponding author upon reasonable request.

\section*{Declaration of competing interest}
The authors declare that they have no known competing financial interests or personal relationships that could have appeared to influence the work reported in this paper.

\section*{Acknowledgements}

This work was supported by the Research Council of Norway through its Center of Excellence funding scheme, project number RCN 262644 (Porelab). IBN thanks the Dept. Of Physics, NTNU Trondheim for her PhD funding. YD and EE have received funding from the European Union’s Horizon Europe research and innovation programme under the Marie Skłodowska-Curie Doctoral Network FLUXIONIC, grant agreement No. 101119598. RT was funded by
the RCN Project ’Sustainable Stable Ground’, grant no. 324486.






\bibliographystyle{elsarticle-num} 
\bibliography{Drying_literature}






\end{document}


\onehalfspacing

\maketitle

\noindent\textbf{Manuscript submitted to:} Journal of Colloid and Interface Science\\
\textbf{Corresponding author:} Eiser E\\
\textbf{Contact:} \texttt{erika.eiser@ntnu.no}

\vspace{0.8em}
\hrule
\vspace{0.8em}

\tableofcontents
\vspace{1em}
\hrule
\vspace{1em}

\section{Supplementary Information text}
\label{sec:text}

\subsection{Estimating the maximum number of Laponite disks that can pack on a single spherical TPM particle} 

To estimate the theoretical maximum number of Laponite disks able to coat a TPM sphere in a single layer of Laponite disks, we make the following assumptions: (1) The Laponite disks have an average radius of 25\,nm and a thickness of 1\,nm, as given by the manufacture of the Laponite clay used; (2) the Laponite disks are oriented perpendicularly to the negatively charged TPM particle surface such that they are sat on their thin, positively charged edge; (3) TPM particles physisorbed to the surface via van der Waals forces can still perform rotational motion along their long axis and therefore take an effective volume of a sphere of the same diameter as that of the disks.

The surface area of a perfectly spherical TPM particle of radius 900\,nm is given in nm$^2$ as, 
\begin{equation*}
A_s=4\pi r^2 = 1.01787602\times 10^{7}\,nm^2,
\end{equation*}
or for a smaller TPM sphere of radius 650\,nm, 
\begin{equation*}
A_s=5.309291585\times 10^{6}\,nm^2.
\end{equation*}

The circular area occupied by one Laponite particle of radius 12.5\,nm is given in nm$^2$ as, 
\begin{equation*}
A_{lap}\approx\pi r^2=7.068583471\times 10^{2}\,nm^2.
\end{equation*}

The maximum number of Laponite disks coating the surface of a single TPM particle is given by, 
\begin{equation*}
N_{lap}\approx\frac{\phi A_s}{A_{lap}},
\end{equation*}
where $\phi$ is the particle packing fraction. We estimate values of $N_{lap}$ for different packing structures with different values of $\phi$, for both TPM particle sizes, as presented in Table\,\ref{tab:N-lap-packing}.

\begin{table}[htbp]
     \caption{Estimated maximum number of Laponite disks able to coat the surface of a single spherical TPM particle (of radius 900 and 650\,nm) in a single layer for different possible packing structures with different packing fractions $\phi$: Hexagonal Close Packing (HCP), Random Close Packing (RCP), Random Loose Packing (RLP), and Random Sequential Adsorption (RSA).}
    \centering
    \begin{tabular}{c|c|c|c}
       Packing structure  & Packing Fraction, $\phi$ & $N_{lap}$ for $r=900\,nm$ & $N_{lap}$ for $r=650\,nm$ \\
       \hline
       HCP & 0.9096 & 18861 & 6832\\
       RCP & 0.84 & 17418 & 6309 \\
       RLP & 0.76 & 15759 & 5708 \\
       RSA & 0.547 & 11343 & 4109
    \end{tabular}
    \label{tab:N-lap-packing}
\end{table}

\textbf{Estimating and comparing the ratio of adsorbed to free Laponite for 0.2\,wt\% and 0.6\,wt\% sample systems}

\begin{figure}[h]
\centering
\includegraphics[width=0.9\linewidth,keepaspectratio]{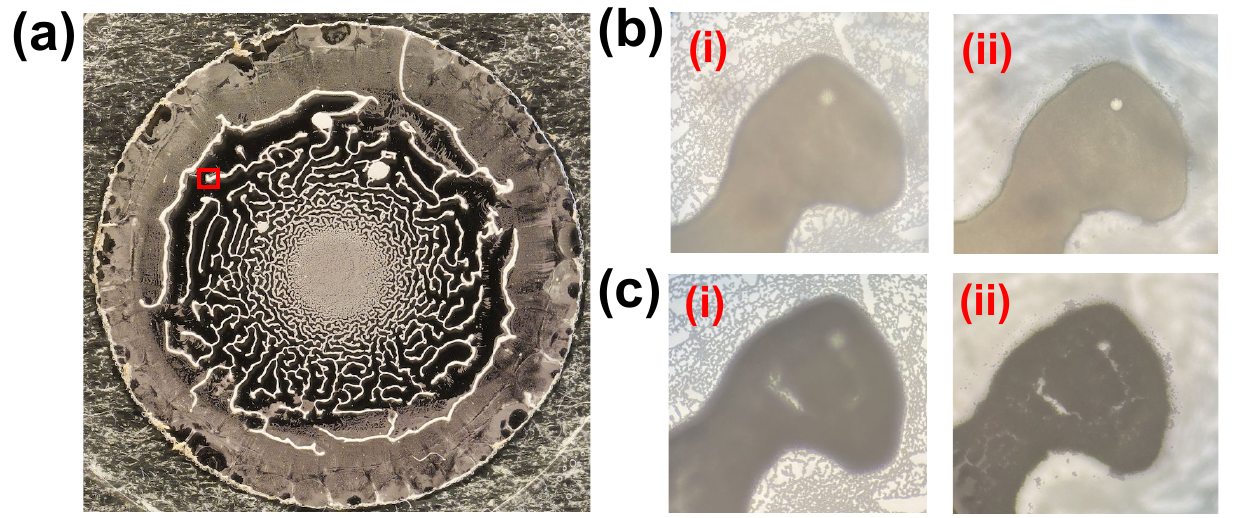}
  \caption{(a) Macrozoom photograph of a 1\,wt\,\% TPM sample with 0.1\,wt\,\% Laponite. (b) Brightfield microscopy images of an outer tip resembling a dinosaur head (red square in (a)) shortly after the entire pattern has formed and a few days later (c). The images were taken by focusing on the top (i) and bottom (ii) surface of the cell. The weaker scattering in (b) reflects that the tip is not yet fully dried.}\label{fig:S1}
\end{figure}

We observe a clear change in drying behaviour for TPM-Laponite droplet systems at around a critical Laponite concentration of approximately 0.2\,wt\% for a 1\,wt\% TPM suspension, as shown in Fig.\,\ref{fig:S1}(a). For a sample of 1\,wt\% TPM in a 0.2\,wt\% aqueous Laponite solution, the  mass realratio of the TPM to Laponite in the system is $1:0.198$, from which we estimate the number ratio of the two particulate species using theoretical estimates for the individual particle masses.   

To find the mass of a single TPM sphere, we find the volume of a perfectly spherical TPM particle of radius 900\,nm, given in cm$^3$ as, 
\begin{equation*}
V_s=\frac{4}{3}\pi r^3=3.053628059\times 10^{-12}\,cm^3,
\end{equation*}
or for a smaller TPM sphere of radius 650\,nm,
\begin{equation*}
V_s=1.15034651\times 10^{-12}\,cm^3.
\end{equation*}
For a solidified TPM sphere, of density $\rho_{\mathrm{TPM}} = 1.314$g\,cm$^3$, the mass of a single TPM sphere of radius 900\,nm in grams is therefore, 
\begin{equation*}
m_s=\rho_{\mathrm{TPM}} V_s=4.01246727\times 10^{-12}\,g,
\end{equation*}
or for a smaller TPM sphere of radius 650\,nm, 
\begin{equation*}
m_s=1.511555314\times 10^{-12}\,g.
\end{equation*}

To find the mass a single Laponite disk, we assume a disk of uniform radius 12.5\,nm and uniform thickness 1\,nm, as stated by the manufacturer of the Laponite clay used, and calculate its cylindrical volume in cm$^3$ as,  
\begin{equation*}
V_{lap}=\pi r^2 h=4.908738521\times 10^{-19}\,cm^3.
\end{equation*}
Taking the Laponite particle density $\rho_{lap} = 2.53$g\,cm$^3$, as stated by the manufacturer of the Laponite clay used, the mass of a single Laponite disk in grams is therefore, 
\begin{equation*}
m_{lap}=\rho_{lap} V_{lap}=1.241910846\times 10^{-18}\,g.
\end{equation*}

We estimate the critical number ratio of TPM to Laponite particles from the mass ratio using the individual particle masses as, 
\begin{equation*}
\frac{1}{m_s}:\frac{0.198}{m_{lap}} \Rightarrow N_{TPM}:N_{lap},
\end{equation*}
which for a system with larger TPM particles of radius 900\,nm gives a critical number ratio, 
\begin{equation*}
N_{TPM}:N_{lap}\approx1:639715,
\end{equation*}
or for a system with smaller TPM particles of radius 650\,nm, 
\begin{equation*}
N_{TPM}:N_{lap}\approx1:240990. 
\end{equation*}

From this, we can then estimate the ratio of adsorbed to free Laponite in the system, assuming only a single adsorption layer, and the effective initial concentration of Laponite in solution, $c_{lap,\text{eff}}$, accounting for the non-contributing adsorbed proportion of the Laponte in the system. This is presented in Table\,\ref{tab:02-adsorbed-v-free-lap} for each packing structure of the single Laponite coating layer and for both TPM particle sizes. 

\begin{table}[htbp]
    \caption{Estimated ratio of adsorbed to non-adsorbed (free) Laponite in a 1\,wt\% TPM (of radius 900 and 650\,nm) in 0.2\,wt\% Laponite solution, and the corresponding effective free Laponite concentration in solution, for the different possible packing structures of the Laponite layer.}
    \centering
    \begin{tabular}{c|c|c|c|c}
        & \multicolumn{2}{c}{$N_{lap}(ads.)$ : $N_{lap}(free)$} & \multicolumn{2}{|c}{$c_{lap,\text{eff}}$, wt\%} \\
        \hline
        Single Layer Packing & $r=900\,nm$ & $r=650\,nm$ & $r=900\,nm$ & $r=650\,nm$ \\
        \hline
        HCP & 1 : 34 & 1 : 35 &  0.194 & 0.192 \\
        RCP & 1 : 37 & 1 : 38 &  0.195 & 0.195 \\
        RLP & 1 : 41 & 1 : 42 &  0.195 & 0.195 \\
        RSA & 1 : 56 & 1 : 59 &  0.196 & 0.197
    \end{tabular}
    \label{tab:02-adsorbed-v-free-lap}
\end{table}

For comparison, we apply the same analysis to a higher concentration sample of 1\,wt\% TPM in a 0.6\,wt\% aqueous Laponite solution, the real mass ratio for which is $1:0.598$. Using the same particle masses as before, we estimate the number ratio of TPM to Laponite particles for samples with $\sim\,3\times$ the Laponite concentration as, 
\begin{equation*}
\frac{1}{m_s}:\frac{0.598}{m_{lap}} \Rightarrow N_{TPM}:N_{lap},
\end{equation*}
which for a system with larger TPM particles of radius 900\,nm gives a critical number ratio, 
\begin{equation*}
N_{TPM}:N_{lap}\approx1:1932067,
\end{equation*}
or for a system with smaller TPM particles of radius 650\,nm, 
\begin{equation*}
N_{TPM}:N_{lap}\approx1:727838. 
\end{equation*}

From this, we again estimate the ratio of adsorbed to non-adsorbed Laponite in the system along with the effective initial concentration of Laponite, $c_{lap,\text{eff}}$ in the solution, as presented in Table\,\ref{tab:06-adsorbed-v-free-lap} for each packing structure of the Laponite coating and both TPM particle sizes. 

\begin{table}[htbp]
    \caption{Estimated ratio of adsorbed to non-adsorbed (free) Laponite in a 1\,wt\% TPM (of radius 900 and 650\,nm) in 0.6\,wt\% Laponite solution, and the corresponding effective free Laponite concentration in solution, for the different possible packing structures of the Laponite layer.}
    \centering
    \begin{tabular}{c|c|c|c|c}
        & \multicolumn{2}{c}{$N_{lap}(ads.)$ : $N_{lap}(free)$} & \multicolumn{2}{|c}{$c_{lap,\text{eff}}$, wt\%} \\
        \hline
        Single Layer Packing & $r=900\,nm$ & $r=650\,nm$ & $r=900\,nm$ & $r=650\,nm$ \\
        \hline
        HCP & 1 : 102 & 1 : 107 &  0.592 & 0.592 \\
        RCP & 1 : 111 & 1 : 115 &  0.593 & 0.593 \\
        RLP & 1 : 123 & 1 : 128 &  0.593 & 0.593 \\
        RSA & 1 : 170 & 1 : 177 &  0.594 & 0.595
    \end{tabular}
    \label{tab:06-adsorbed-v-free-lap}
\end{table}

From these estimates, we may conclude that the effect of a single layer of Laponite being adsorbed to the TPM particles' surface does not meaningfully change the bulk solution concentration of Laponite with respect to its ageing behaviour, irrespective of the packing behaviour of Laponite. However, a multiple layer coating is, in principle, a possibility. 

\subsection{From a photograph to a cleaned network} 

\begin{figure}
  \centering
  \includegraphics[width=1\linewidth,keepaspectratio]{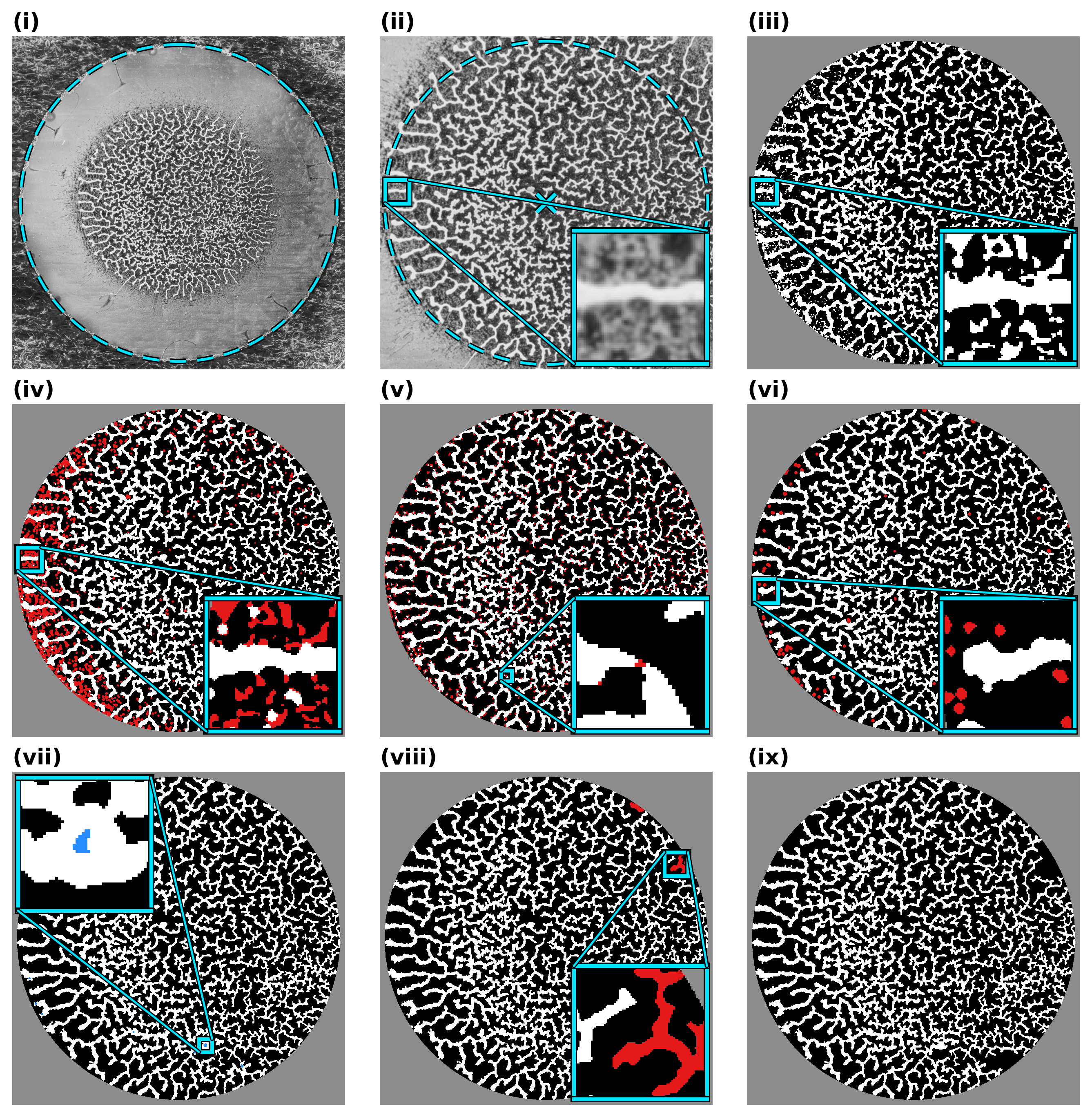}
  \caption{Image processing of a drying pattern of pure 0.6\,wt\% ilite clay suspension in 8 steps\,\cite{hennig2026arc}.(i) Cropping out the cell from the image. (ii) Setting a maximal radius of the pattern formation stage, based on contrast, then blur the image slightly with a Gaussian blur. (iii) Thresholding by Otsu's algorithm. (iv) Removal of low-contrast clusters that were part of the monolayer, not the pattern. (v) Removal of thin fingers and smoothening of edges by thinning and re-expanding the white pixels. (vi) Application of a labelling algorithm to remove small isolated clusters. (vii) Filling dark holes within the pattern network, also by a labelling algorithm. (viii) Remove isolated branches at the rim. (ix) Final image.}\label{fig:S9}
\end{figure}

We perform image analysis on macro-zoom photographs of our drying patterns using the so called Arc-Length Analysis tool introduced by Hennig \textit{et al.}\,\cite{hennig2026arc,hennig2026colloid}. For this, we first crop and binarize the photographs. We detail the process performed on a pattern obtained from drying a aqueous solution containing 0.6\,wt\% ilite clay as shown in  Fig.\,\ref{fig:S9}. We then apply the Zhang-Suen skeletonization method \cite{Zhang_Suen_1984} on the binarized image, which is further analysed employing the skan library \cite{Nunez-Iglesias_etal_2018} to obtain the junctions and streaming orders we use for the deflection angles in Fig.\,\ref{fig:S11} and branching angles in Fig.\,\ref{fig:S12}.

\textbf{Choosing a centre-point}
In these roughly radial, disordered patterns, the choice of centre will be important for any radial analysis.
Yet, there is no obvious method to select the centre unambiguously, in particular, when we do not have temporal information on the drying.
The simplest method is to select the centre of mass of the whole pattern.
However, this choice is biased by thick outer fingers, which may not be perfectly evenly distributed.
Therefore, we use the definition of an `entropy centre' (described in full in \cite{hennig2026arc}), which we summarize here.
We start by an initial guess, for instance the centre of mass, and select an $N\times N$ window around this initial guess and a set of relevant radii, $r_{max}$ around the analysis radius and $r_{min}$ around the aggregation radius. 
For each of the $N^2$ points in the window of interest, we draw the telegraph signal $\mathcal{T}(\theta, r; X_i)$ defined as 1 in the pattern and 0 outside the pattern.
We may integrate over radii to get $\mathcal{T}_S(\theta; X_i) = \frac{1}{r_{\text{max}} - r_{\text{min}}} \int_{r_{\text{min}}}^{r_{\text{max}}} \mathcal{T}(r, \theta; X_i) \mathrm{d}r$.
From this signal, it is possible to find the density of the power spectrum $G(\hat{\theta})$ of Fourier mode $\hat{\theta}$, which we use to compute the information entropy
$$S(X_i) = -\int_0^\infty G(\hat{\theta}; X_i) \ln{G(\hat{\theta}; X_i)} \mathrm{d}\hat{\theta}.$$

\begin{figure}
  \centering
  \includegraphics[width=1\linewidth,keepaspectratio]{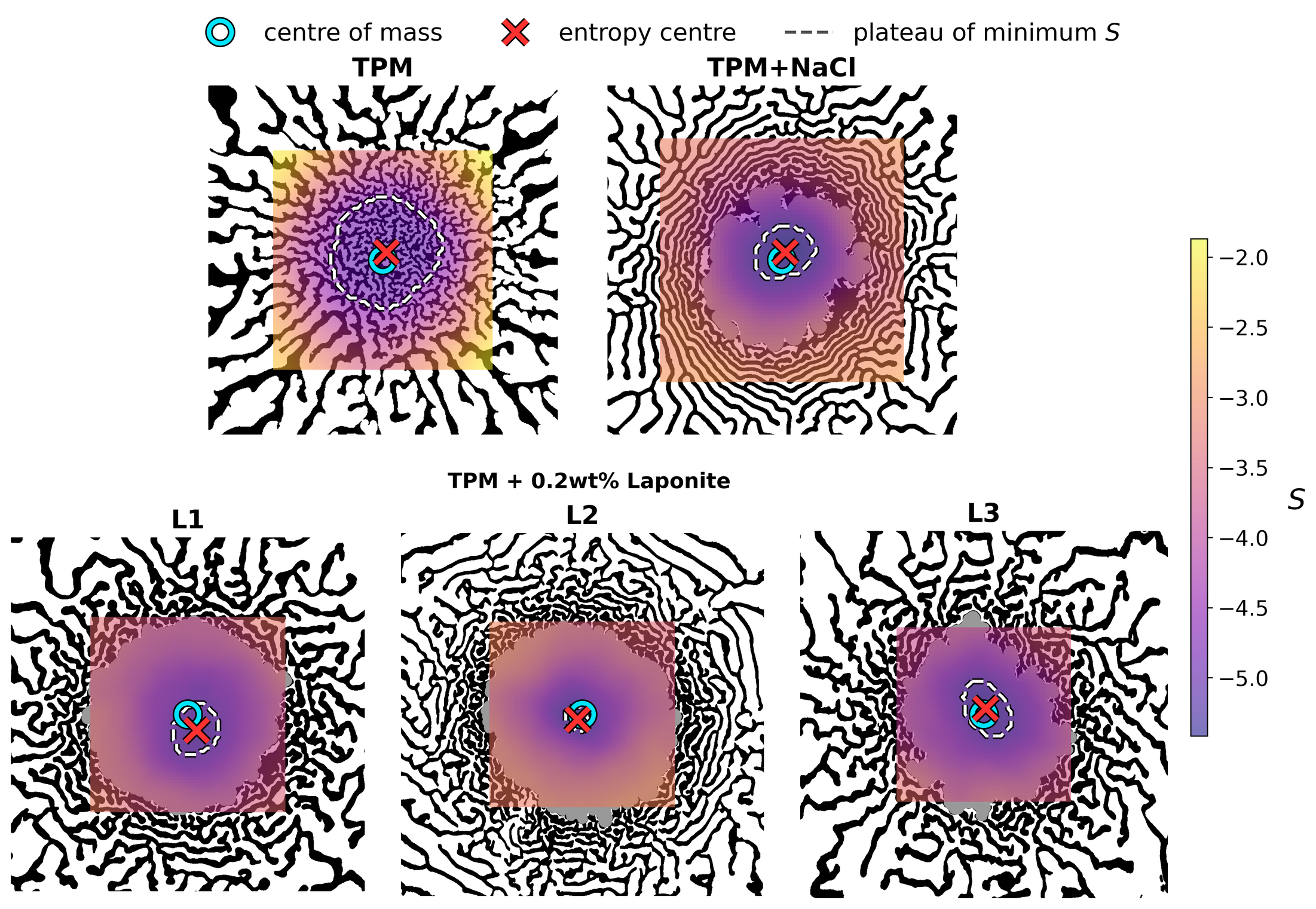}
  \caption{Maps of the information entropy calculations to determine the entropy centre, compared with the centre of mass of the patterns\,\cite{hennig2026arc}. We studied 5 samples, all containing 1\,wt\% TPM particles. As the definition of the centre matters in the calculation of the deflection angles, we use both in our resulting distributions in Fig. \ref{fig:S11}.}\label{fig:S10}
\end{figure}

\begin{figure}
\centering
\includegraphics[width=1\textwidth,keepaspectratio]{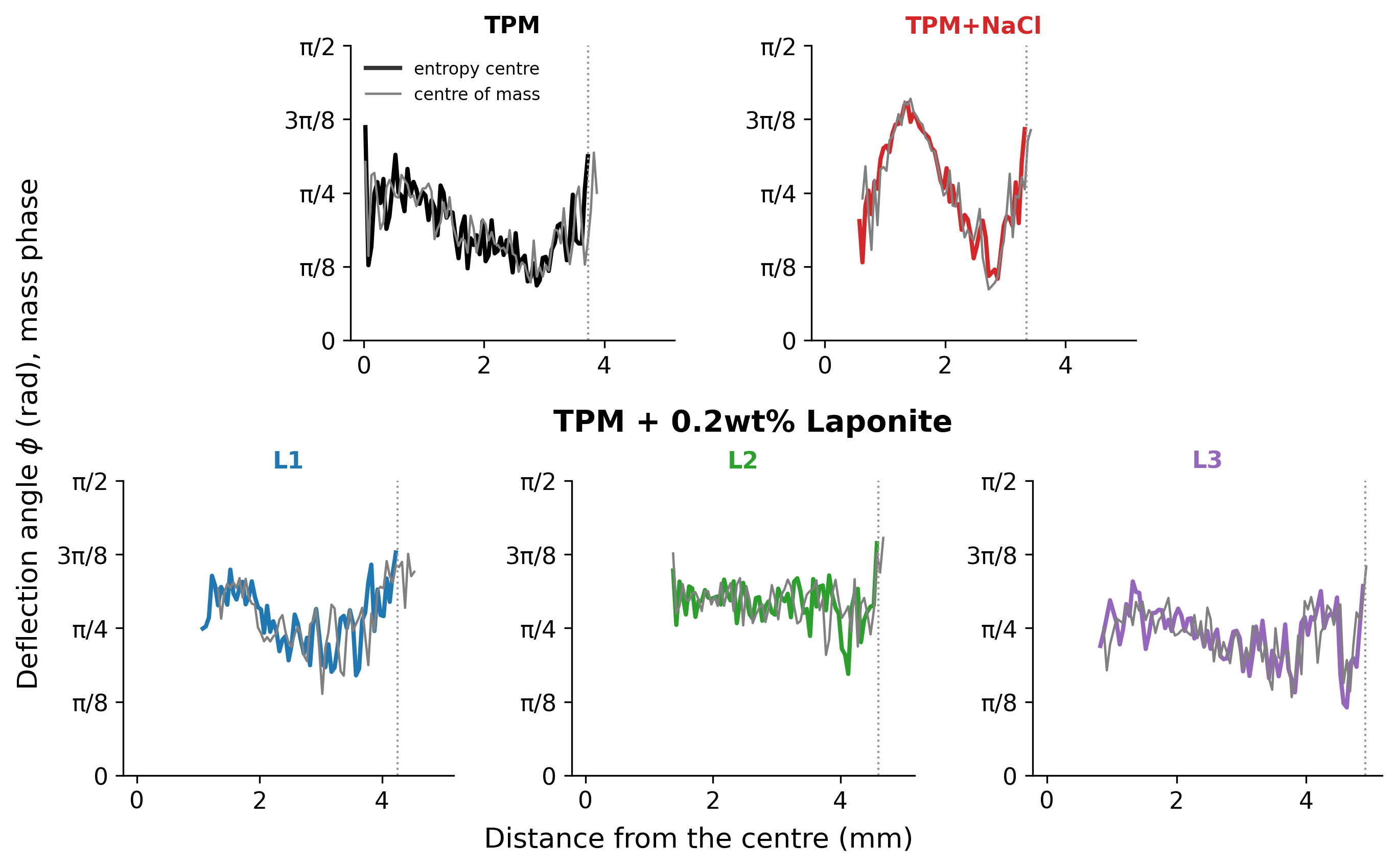}
\caption{Average deflection angles of each pattern evolving with radius from the centre, as in\,\cite{hennig2026colloid}. As the centre-point of such patterns carry some ambiguity, we show the calculation with two different definitions: The centre of mass and the entropy centre, as seen in Fig.\,\ref{fig:S10}.}\label{fig:S11}
\end{figure}

\begin{figure}
\centering
\includegraphics[width=.8\textwidth,keepaspectratio]{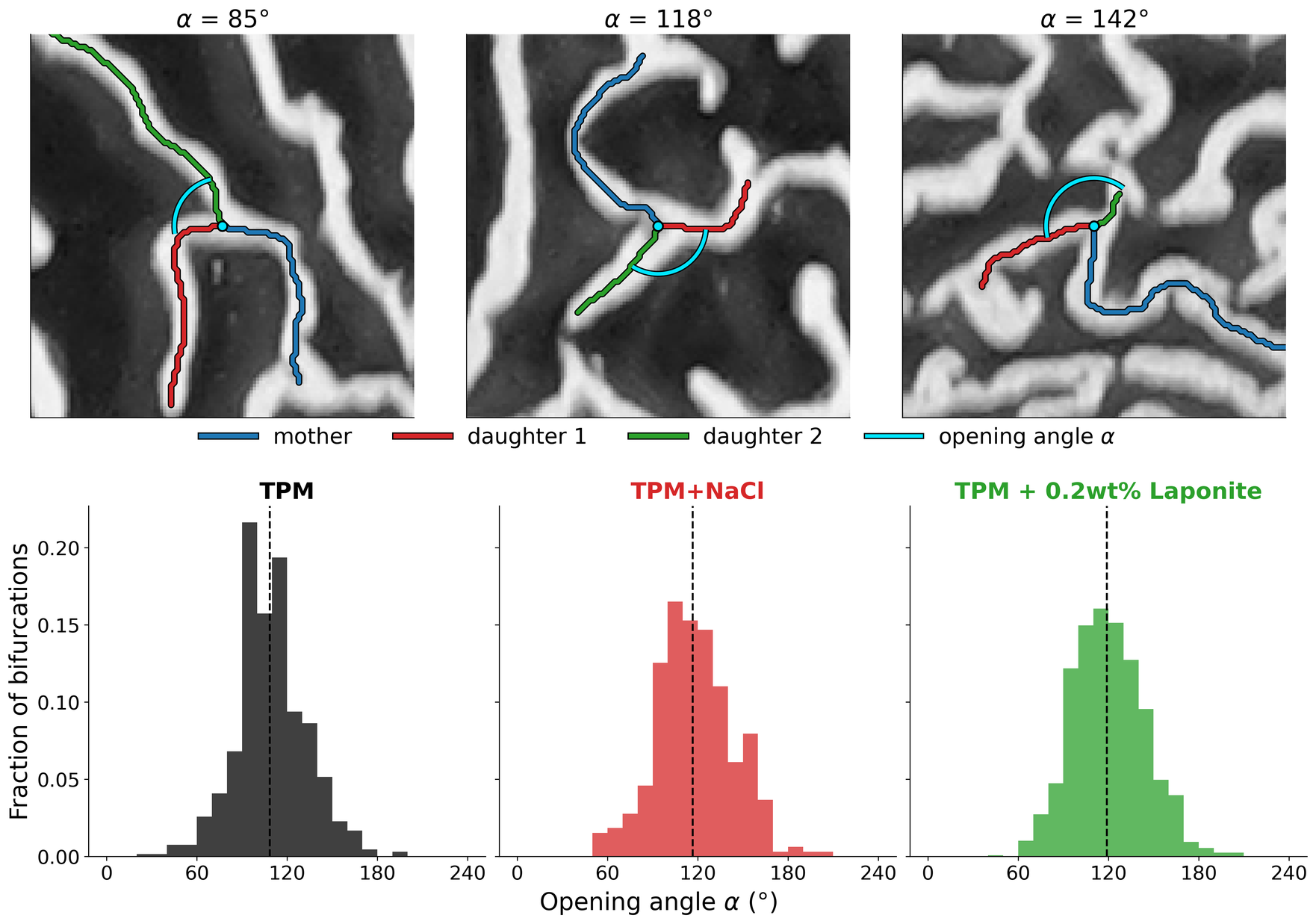}
\caption{Opening angles of the 5 colloidal patterns we introduce in Fig.\ref{fig:S10}. The top row contains 3 close-up images of pattern L2, where we show one small, one typical and one more obtuse angle at $85^\circ$, $118^\circ$ and $142^\circ$, respectively. The final distribution of opening angles are shown in the lower row, where the TPM + 0.2\,$wt\%$ Laponite samples are grouped together.}\label{fig:S12}
\end{figure}

The `entropy centre' is then defined as the point of minimal entropy, which we show in Fig.\,\ref{fig:S10} with the selected windows of interest and mass centres. 
For all patterns we use in this analysis, the entropy centre and mass centre are separated by less than 0.3\,mm.

\textbf{Opening angles}
The opening angle in a branch is a typical characteristic to discriminate between pattern formation mechanisms. 
For instance, Lemaire \emph{et al.} studied the transition from viscous fingers to viscoelastic fracturing, where the opening angle is a clear discriminator between the two patterns. 
The classical result for Laplacian growth, like viscous fingering or branching in river networks, is an opening angle of $2\pi/5\approx72^\circ$ \cite{Devauchelle_etal_2012}, while viscoelastic fracturing is characterized by $90^\circ$ junctions.

We measure the opening angles of the junctions in the patterns we introduce in Fig.\,7 in the main text.
The resulting distributions of opening angles with some examples are shown in Fig.\,\ref{fig:S12}. 
To obtain these distributions, we define the opening angle as the angle between two `daughter' branches, \emph{i.e.} the \emph{outer} fingers that merge into one `mother' branch.
We use the Horton-Strahler streaming order of the network to determine the merged finger; when there is a tie in the streaming orders, we use proximity to the centre to determine the `mother' branch in the bifurcation.
The opening angle is measured by traversing 70\,$\mu$m or roughly 2 finger thicknesses from the junction in all 3 fingers.
This choice is somewhat arbitrary, but is far enough away from the junction to avoid rasterization errors, but still close enough so the tortuosity or streaming length does not skew the measured angle. 

The opening angle changes slightly when adding salt or Laponite to the evaporating droplet, averaging $108^\circ$ for the pure TPM sample and $119^\circ$ for the Laponite patterns. 
Considering the results of Lemaire \emph{et al.} \cite{Lemaire1991viscoelastic}, it is not surprising that the addition of elasticity in the droplet leads to more crack-like junctions.

\begin{figure}
\centering
\includegraphics[width=1\textwidth,keepaspectratio]{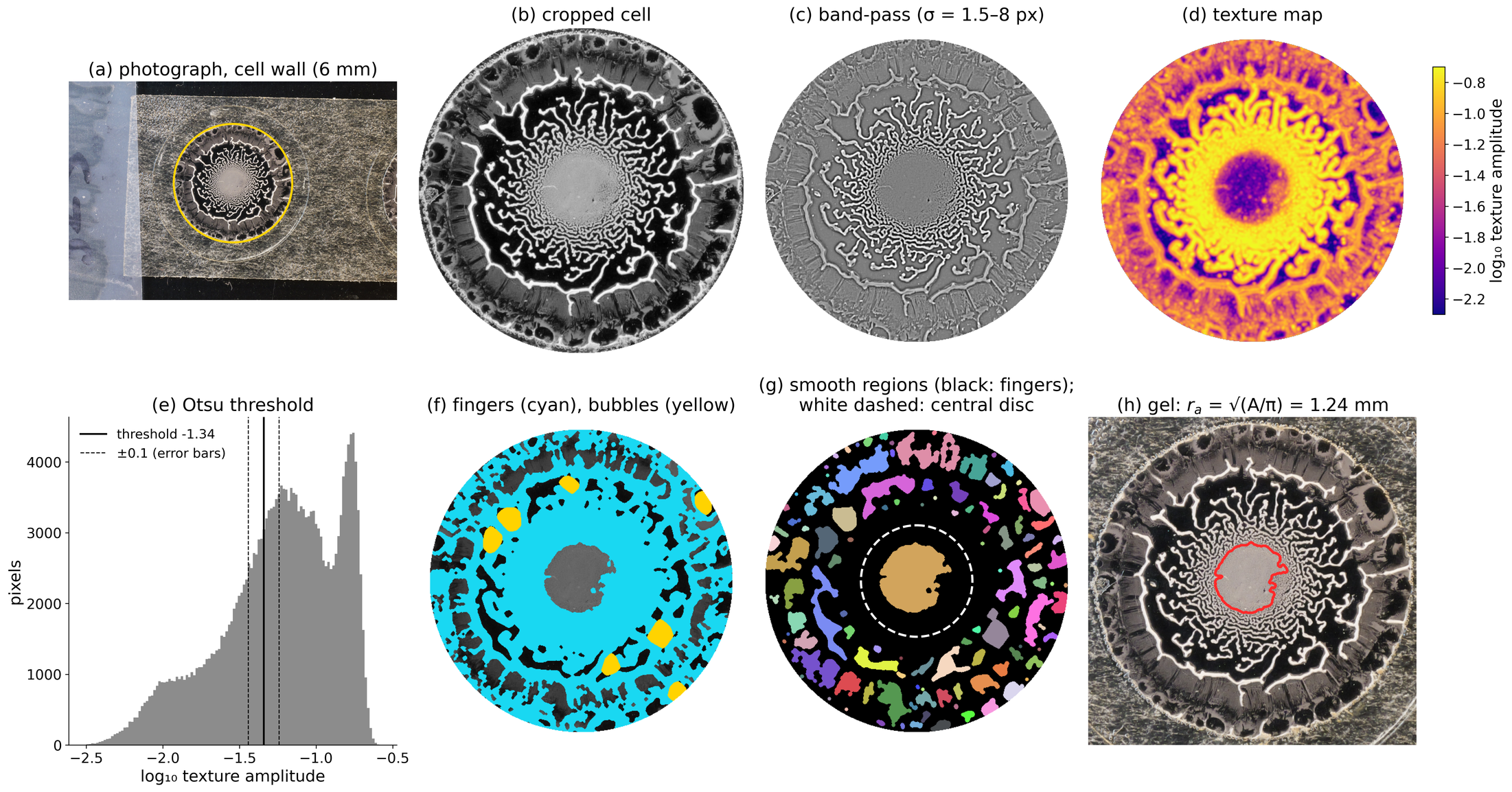}
\caption{Image processing to obtain aggregation or gelation radius from the imaged patterns. (a) crops the image and sets the pixel size from the cell dimensions to obtain the cropped cell image (b). (c) is a band-pass filter by blurring the image (Gaussian blur, $\sigma = 1.5$\,px) and subtracting a more strongly blurred image ($\sigma = 8$\,px). (d) is the resulting texture scores, similar to the work by Laws \cite{laws_rapid_1980} which we threshold by Otsu's method (e), where we alter the threshold values to set the error bars. Then, we use a labelling algorithm on both phases to remove bubbles (f) which may skew the result, and to isolate the low-texture clusters (g). We pick the largest central cluster as the aggregated area, which we convert to an aggregation radius $r_a=\sqrt{A/\pi}$ and outline the cluster on top of the original photograph (h).}\label{fig:S13}
\end{figure}

\begin{figure}
\centering
\includegraphics[width=1\textwidth,keepaspectratio]{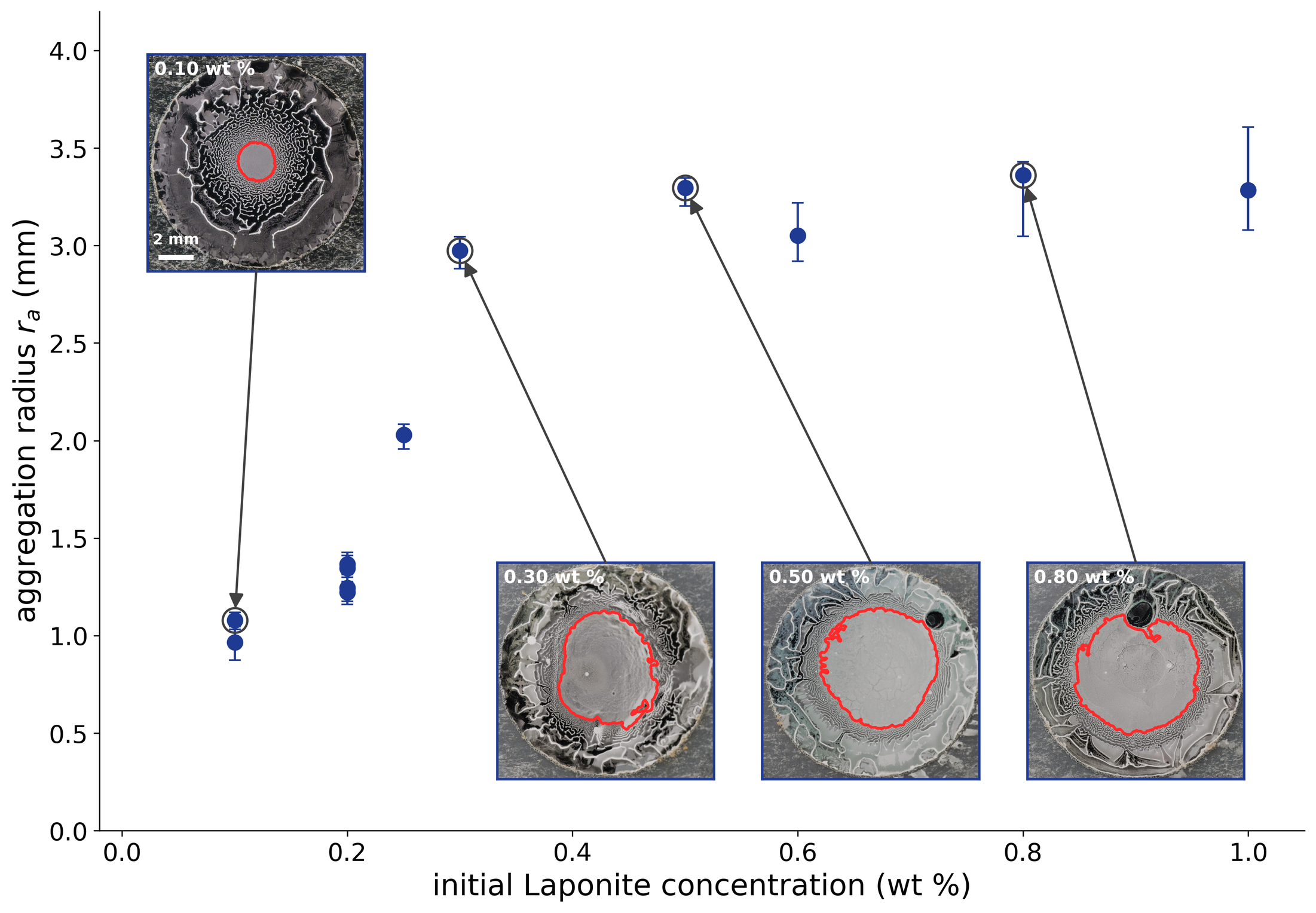}
\caption{Measured aggregation radius for various concentrations of the Laponite patterns, some shown as insets. The error bars are computed by offsetting the threshold value by $\pm 0.1$ in the logarithm of the texture amplitude score, as shown in Fig.\,\ref{fig:S13}(e).}\label{fig:S14}
\end{figure}

\textbf{Aggregation radius}
In order to obtain and quantify the aggregation radius from the images, we use the fact that the central gel is fairly uniform in pixel intensity. 
Therefore, we use the analysis method illustrated in Figure \ref{fig:S13} to pick out the area of the aggregate $A_a$, which we convert to an effective radius by $r_a=\sqrt{A_a/\pi}$. 
We find that the aggregation radius increase with initial Laponite concentration, simply as the central droplet will reach a critical gelation concentration earlier. 
The measured aggregation radii for various initial Laponite concentrations is shown in Figure \ref{fig:S14}. 
However, as Laponite solutions are time-dependent and the gelation concentration is complex, we cannot easily derive an expected or theoretical aggregation radius.

\clearpage

\section{Supplementary Figures}
\label{sec:figures}

\begin{figure}[h]
\centering
\includegraphics[width=0.9\linewidth,keepaspectratio]{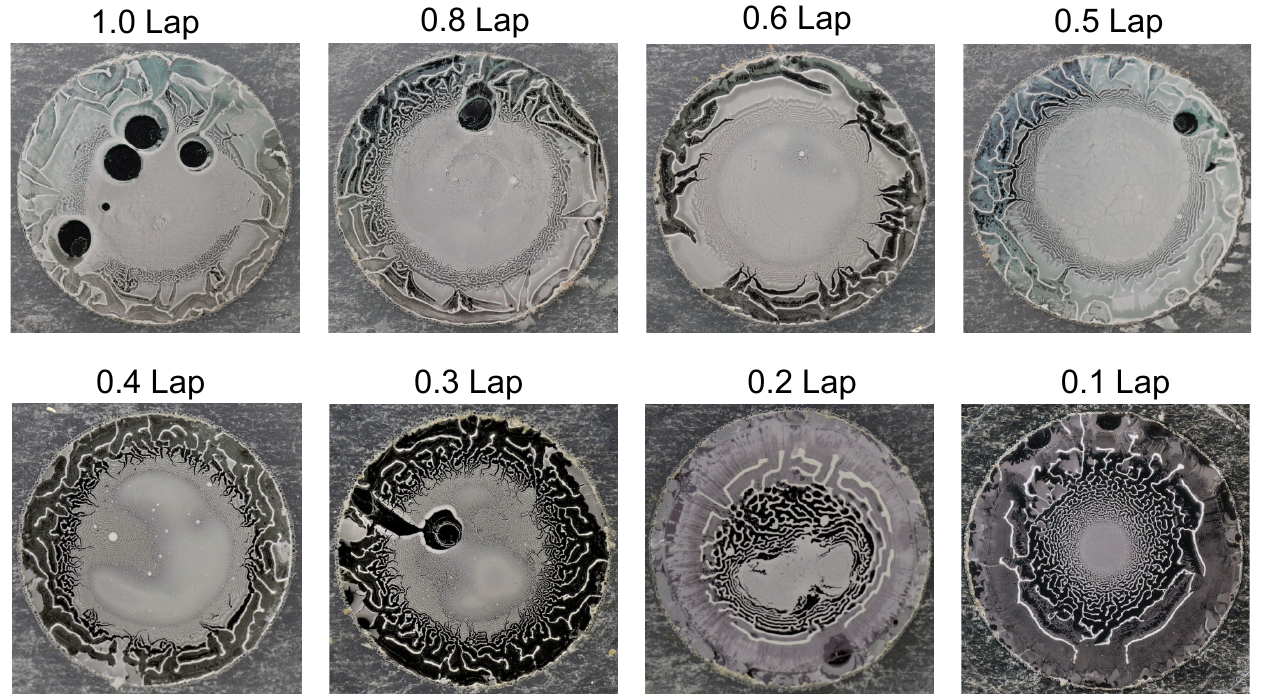}
  \caption{Comparison of samples prepared with 1wt\,\% of 1.8\,$\mu$m large TPM particles and varying Laponite concentrations. Photographs were taken with a 1:1 macrozoom in reflection.}\label{fig:S2}
\end{figure}

\begin{figure}[h]
  \centering
  \includegraphics[width=.8\linewidth,keepaspectratio]{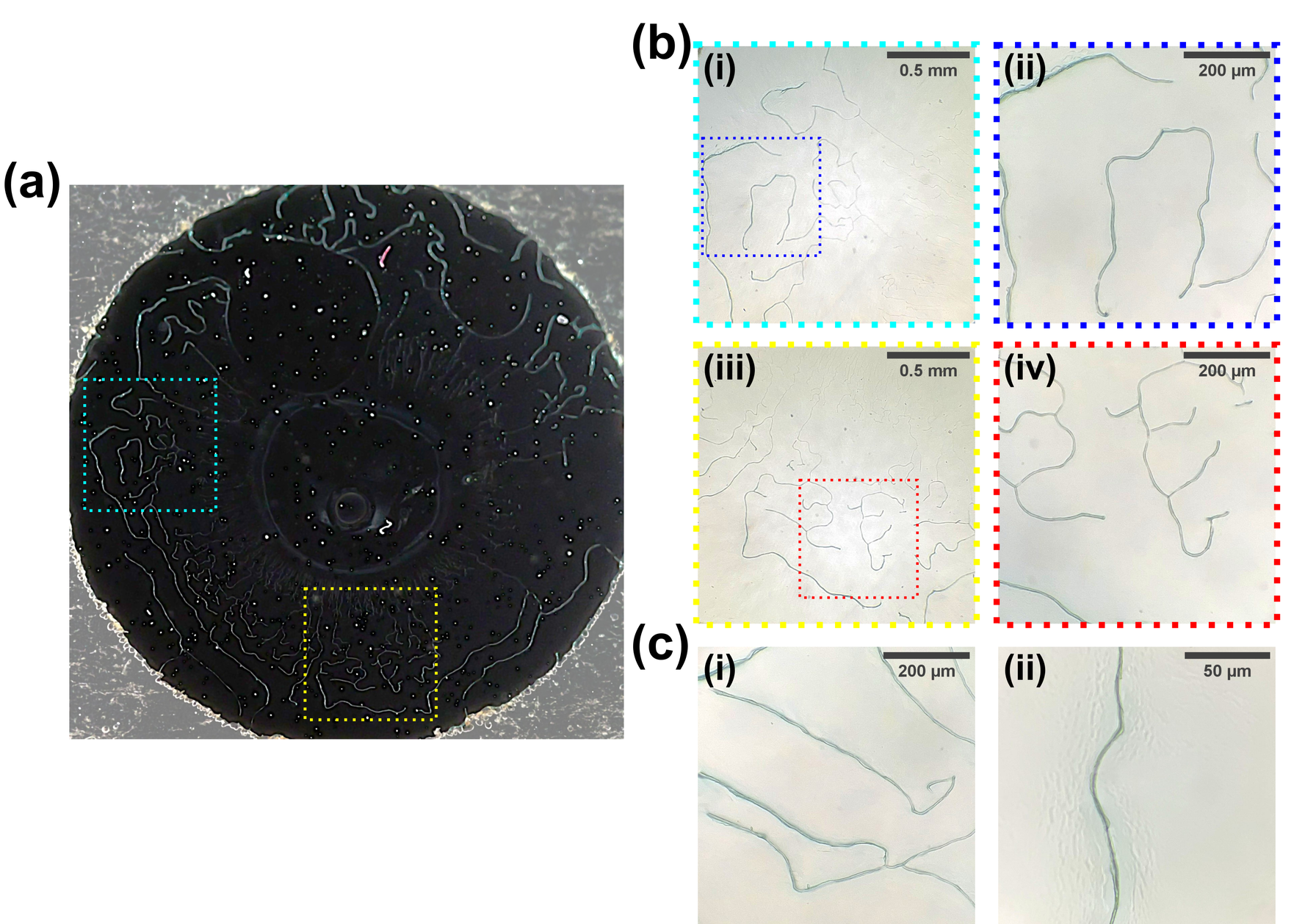}
  \caption{Images of the pattern and structure formed by drying a droplet of 0.6wt\% Laponite solution, without any colloids, but with a small quantity of methylene blue dye added to increase contrast and better visualise where the clay is, under the same confinement conditions described in the main text. (a) Photograph of entire sample. (b) Brightfield microscopy images of some of the outer ridges of gelled clay from the sample in (a) at 40x magnification in (i) and (iii) and at 100x magnification in (ii) and (iv). (c) Brightfield microscopy image of more Laponite gel ridges from another sample equivalent to that in (a) at 100x magnification. (d) Bright-field microscopy image of a single Laponite gel ridge from the same sample as in (c) but at 400x magnification.}\label{fig:S3}
\end{figure}

\begin{figure}[t!]
\centering
\includegraphics[width=1\textwidth,keepaspectratio]{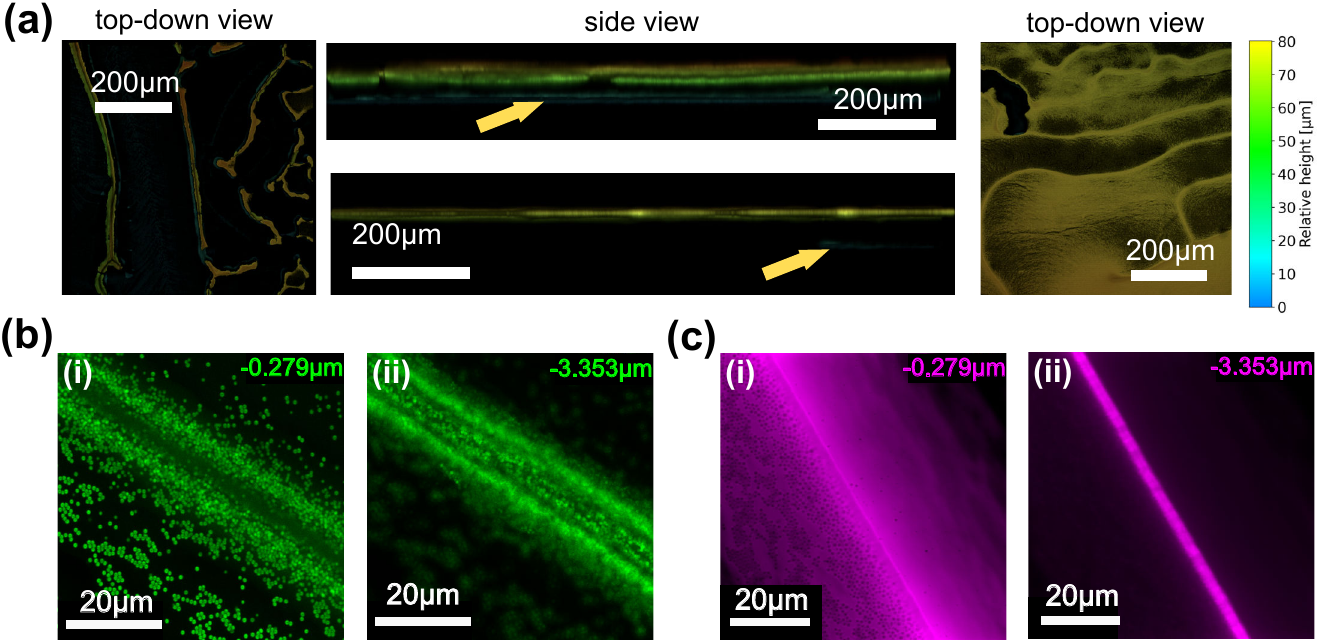}
\caption{(a) Further confocal images of the sample with 1\,wt\% of green fluorescent TPM particles and 0.6\,wt\% Laponite shown in the main text in Fig.\,5: the left images show the integrated fluorescence of the colloids near and inside the bigger ridges in the outer fractured regions, while the right images show the gelled regions between thinner ridges  filled with partial monolayers of stegloids (corresponding to the darkfield images in Fig.\,5). The projected side views show that there are no colloids between the patterns on the top and bottom glass surfaces of the cell. Many more stegloids are accumulated at the top, while much fewer are at the bottom surface as indicated by the yellow arrows. (b) Zoomed-in confocal images of the stegloids (dyed green) deposited at the coverslip (i) and near the lower end of an outer ridge (ii). (c) In a sample with similar composition but where the water is dyed (pink) while the stegloids are not, latter appear as dark dots at the coverslip (i). At a depth of -3.353\,$\mu$m the centre of the ridge appears almost purely pink (ii), indicating that the centre of the ridges contains mainly a pure Laponite gel.}\label{fig:S4}
\end{figure}

\begin{figure}
\centering
\includegraphics[width=\linewidth,keepaspectratio]{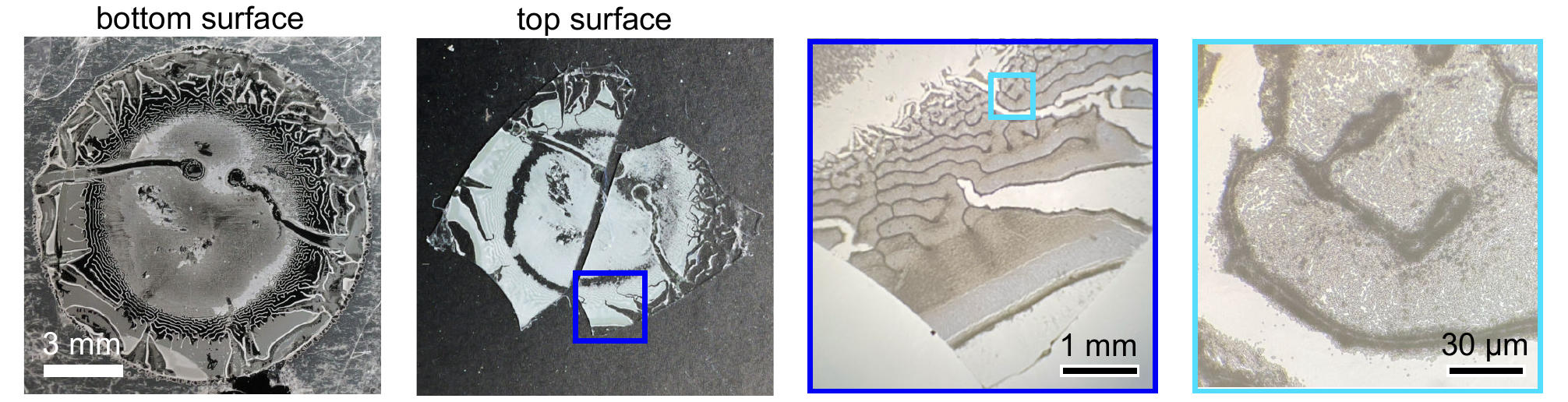}
  \caption{Photographs of an opened 1\,wt\% TPM sample with 0.6\,wt\% Laponite after drying, showing the patterns forming on the bottom and top surfaces of the cell. The two brightfield-microscopy images on the right show zoomed-in regions of the pattern on the coverslip (blue and cyan squares).}\label{fig:S5}
\end{figure}

\begin{figure}
    \centering
    \includegraphics[width=\linewidth]{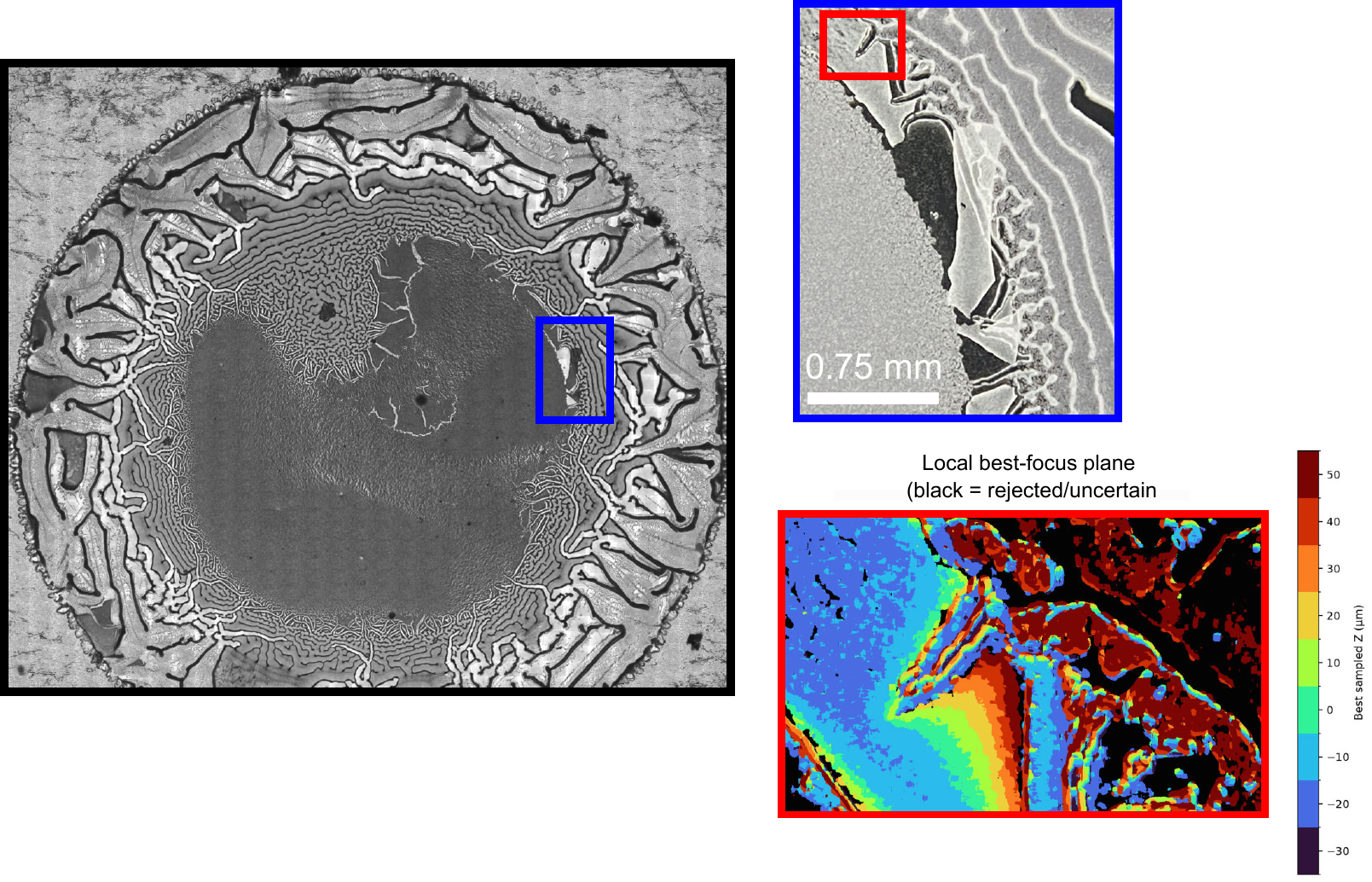}
    \caption{
        Optical characterisation of a curved flake that has detached from the bottom surface of a dried 1\,wt\% TPM sample with 0.6\,wt\% Laponite (blue box).
        The stitched together, optical micrograph on the left shows almost the entire sample, with a photograph showing a zoomed-in region with a flake that has come off the lower support surface. In the selected region of interest (red box) we show a colour-coded map that corresponds to the spatial distribution of the local best-focus positions, obtained from optical microscopy images acquired at axial positions ranging from $-30$ to +50\,$\mu$m in steps of 10\,$\mu$m.
        The local focus score was calculated from the intensity gradients and normalised independently at each lateral position across the selected focal planes.
        Colours indicate the $z$-position at which the maximum local focus score was obtained, while black regions correspond to insufficiently resolved or uncertain focal positions.
        The spatial variation in the best-focus positions along the flake provides evidence of its out-of-plane curvature.
        An animation showing the evolution of the locally in-focus regions along the $z$-direction is available
        \href{https://yd-porelab.github.io/Sample-130-3D-Reconstruction/local_focus_evolution.gif}{here}.
    }
    \label{fig:S6}
\end{figure}

\begin{figure}
    \centering
    \includegraphics[width=0.95\linewidth]{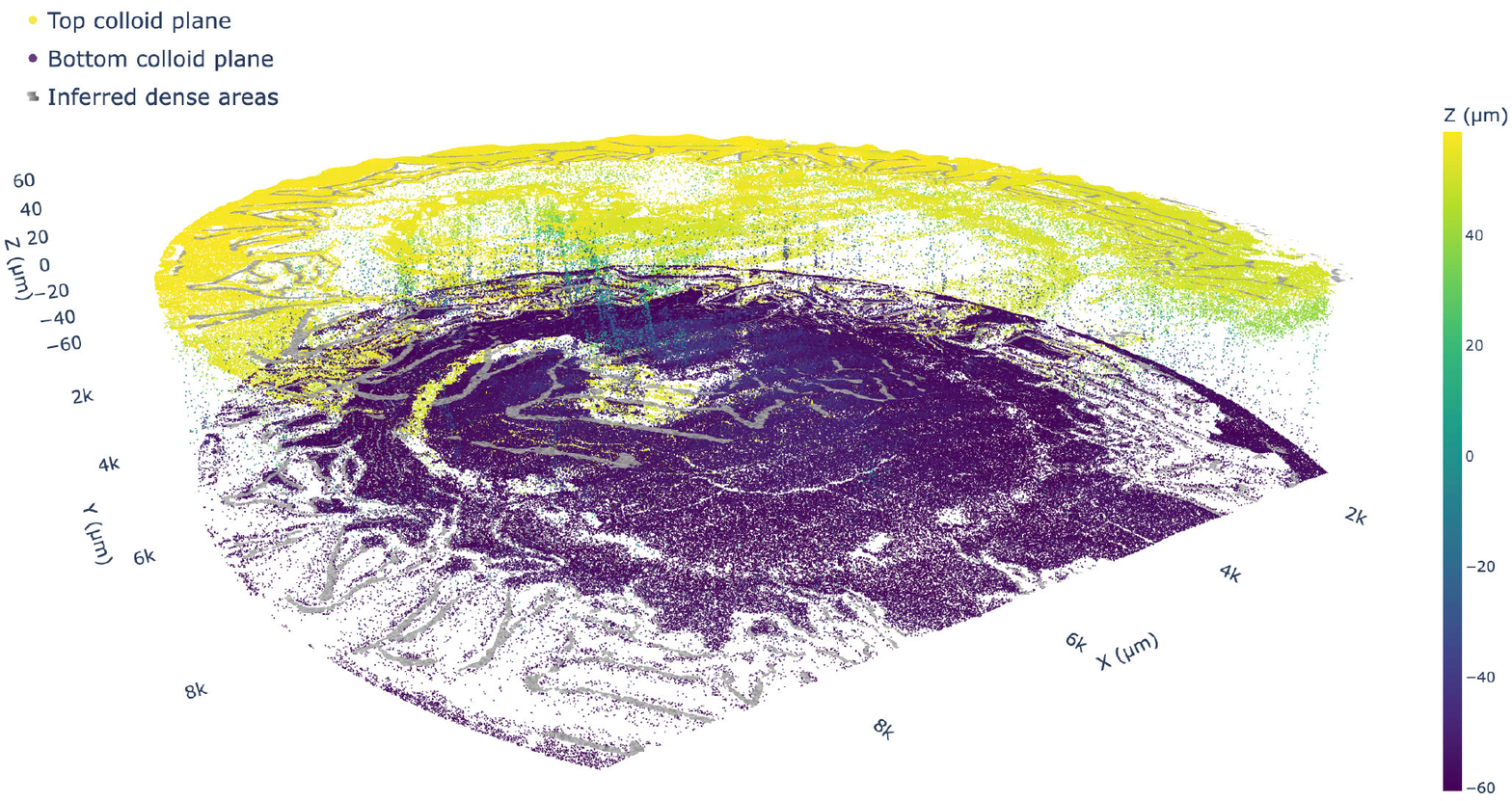}
    \caption{
        Three-dimensional reconstruction of the sample shown in Fig.\,\ref{fig:S5}. The reconstruction was obtained from a series of brightfied-microscopy images acquired at successive focal positions using a motorised microscope stage. For each z-position we obtained an $x-y$ imaged by stitching image tiles taken with a 40$\times$ objective. The spatial positions of individual colloidal particles were estimated by analysing their focus-dependent image contrast.
        In densely packed regions, where individual particles could not be reliably resolved, the reconstructed structures were supplemented by image segmentation and spatial inference.
        The resulting visualisation illustrates the three-dimensional organisation of the stegloid assembly and its structural heterogeneity.
        The vertical scale is exaggerated relative to the lateral dimensions to emphasise variations in the axial direction.
    }
    \label{fig:S7}
\end{figure}

\begin{figure}
  \centering
  \includegraphics[width=0.95\linewidth,keepaspectratio]{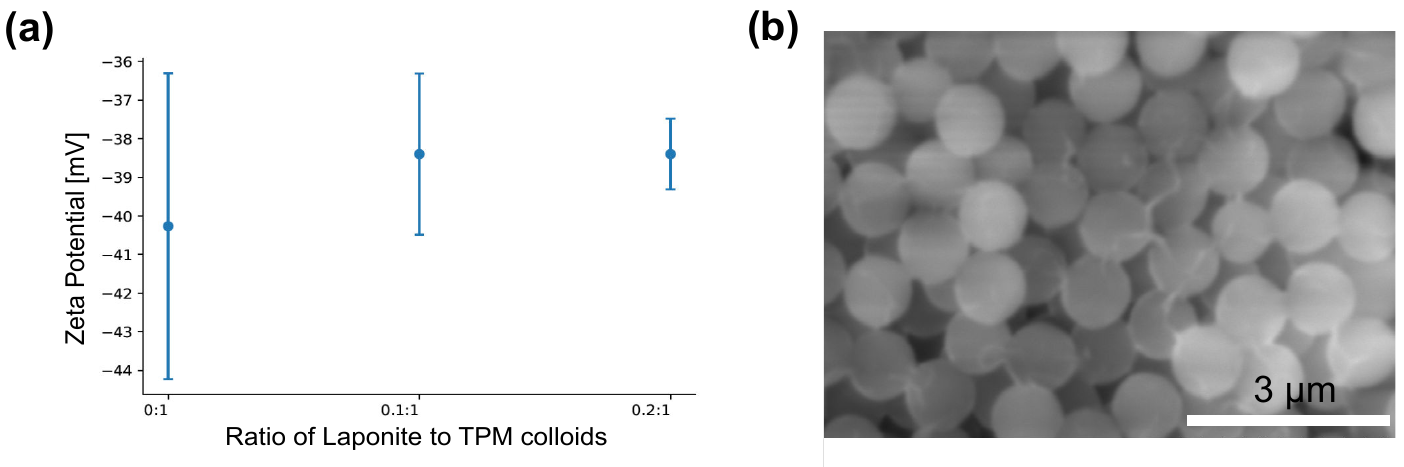}
  \caption{(a) Mean Zeta-potentials of 1.3\,$\mu$m TPM particles with varying quantities of additional Laponite. The error bars correspond to the standard deviation. The given Laponite to TPM ratios correspond to the ratio of the weight percentage of each component before the sample was diluted down for measurement. For example, the 0.1:1 value represents a sample containing 0.1wt\,\% Laponite and 1\,wt\% TPM particles. (b) SEM image of a dried sample of the same TPM sample prepared with a 0.2:1 ratio of Laponite. The TPM particles shrink considerable when dried. Using an acceleration voltage of 15\,kV for the electron beam, the resolution is too small to resolve the Laponite disk, but the white vail across the colloids suggest the presence of the clay particles.}\label{fig:S8}
\end{figure}

\pagebreak
\clearpage

\label{sec:references}



\bibliographystyle{elsarticle-num} 
\bibliography{Drying_literature}
